\documentclass[prd,amsmath,notitlepage,twocolumn,superscriptaddress,nofootinbib]{revtex4-2}

\usepackage[utf8]{inputenc}

\usepackage{graphicx}
\usepackage{float}
\usepackage{epstopdf,cancel}
\usepackage{epsf,latexsym,bbm,euscript}
\usepackage{amssymb,amsmath}
\usepackage{mathtools}
\usepackage{times,graphics}
\usepackage{soul,xcolor}
\usepackage{mathtools}
\usepackage{tensor}
\usepackage[normalem]{ulem}
\usepackage{setspace}
\usepackage{enumitem}
\usepackage{accents}
\usepackage{booktabs}
\usepackage[caption=false]{subfig}
\usepackage{etoolbox}
\usepackage{titlesec}
\usepackage{siunitx}
\usepackage{bm}

\definecolor{arxivlink}{RGB}{0,140,220}
\definecolor{doilink}{RGB}{10,30,160}

\usepackage{url,hyperref}
\hypersetup{colorlinks,linkcolor={blue!55!black},citecolor={red!50!black},urlcolor={doilink},breaklinks=true}

\makeatletter
\newcommand*{\defeq}{\mathrel{\rlap{%
			\raisebox{0.3ex}{$\m@th\cdot$}}%
		\raisebox{-0.3ex}{$\m@th\cdot$}}%
	=}
\newcommand*{\eqdef}{=\mathrel{\rlap{%
			\raisebox{0.3ex}{$\m@th\cdot$}}%
		\raisebox{-0.3ex}{$\m@th\cdot$}}%
}
\makeatother

\makeatletter
\g@addto@macro\bfseries{\boldmath}
\makeatother

\makeatletter
\def\thesubsection{\thesection.\arabic{subsection}}
\def\p@subsection{}
\def\p@subsubsection{\thesubsection.}
\makeatother

\titleformat{\section}[hang]
{\normalfont\normalsize\bfseries\MakeUppercase}
{\thesection.}{0.75em}
{\raggedright}

\titleformat{\subsection}[hang]
{\normalfont\normalsize\bfseries}
{\hspace{1em}\thesubsection.}{0.5em}
{\hspace{0pt}\raggedright}

\titleformat{\subsubsection}[hang]
{\normalfont\normalsize\bfseries}
{\thesubsubsection.}{1em}{\raggedright}

\titlespacing*{\section}{0pt}{4mm}{1mm}
\titlespacing*{\subsection}{0pt}{3mm}{0.5mm}
\titlespacing*{\subsubsection}{0pt}{2.25mm}{0.25mm}

\apptocmd{\appendix}{%
	\titleformat{\section}[hang]
	{\normalfont\normalsize\bfseries}
	{Appendix \thesection:}{0.5em}{\raggedright}%
	\titlespacing*{\section}{0pt}{3mm}{0.5mm}%
}{}{}

\usepackage{scalerel}
\usepackage{tikz}
\usetikzlibrary{svg.path}
\definecolor{orcidlogocol}{HTML}{A6CE39}
\tikzset{
	orcidlogo/.pic={
		\fill[orcidlogocol] svg{M256,128c0,70.7-57.3,128-128,128C57.3,256,0,198.7,0,128C0,57.3,57.3,0,128,0C198.7,0,256,57.3,256,128z};
		\fill[white] svg{M86.3,186.2H70.9V79.1h15.4v48.4V186.2z}
		svg{M108.9,79.1h41.6c39.6,0,57,28.3,57,53.6c0,27.5-21.5,53.6-56.8,53.6h-41.8V79.1z M124.3,172.4h24.5c34.9,0,42.9-26.5,42.9-39.7c0-21.5-13.7-39.7-43.7-39.7h-23.7V172.4z}
		svg{M88.7,56.8c0,5.5-4.5,10.1-10.1,10.1c-5.6,0-10.1-4.6-10.1-10.1c0-5.6,4.5-10.1,10.1-10.1C84.2,46.7,88.7,51.3,88.7,56.8z};
	}
}
\newcommand\orcidlink[1]{\href{https://orcid.org/#1}{\mbox{\scalerel*{
				\begin{tikzpicture}[yscale=-1,transform shape]
				\pic{orcidlogo};
				\end{tikzpicture}}{X}}}}

\def\sg{\textsl{g}}
\newcommand{\g}{{\textsl{g}}}
\def\cO{\mathcal{O}}

\newcommand{\be}{\begin{equation}}
\newcommand{\ee}{\end{equation}}
\newcommand{\ba}{\begin{eqnarray}}
\newcommand{\ea}{\end{eqnarray}}
\def\half{\tfrac{1}{2}}

\def\6{{\langle}}
\def\9{{\rangle}}
\newcommand{\pad}{\partial}

\def\rin{\text{in}}
\def\rou{\text{out}}

\def\aA{\mathsf{A}}
 
\def\ab{\mathsf{b}}
\def\ak{\mathsf{k}}
\def\al{\mathsf{l}}
\def\an{\mathsf{n}}

\def\am{\mathsf{m}}
\def\ap{\mathsf{p}}

\def\au{\mathsf{u}}
\def\ave{\mathsf{e}}
\def\aw{\mathsf{w}}
\def\ax{\mathsf{x}}
\def\az{\mathsf{z}}

\newcommand{\Da}{\mathcal D}

\newcommand\eA{{\EuScript{A}}}
    \newcommand{\Avec}{\bm{\eA}}

\def\eL{\EuScript{L}}
\def\eP{\EuScript{P}}

\def\bfL{\mathbf{L}}

\def\hbz{\hat{\mathbf{z}}}

\def\bxi{\bm{\xi}}

\def\cal{\mathring{\al}}

\def\cb{\mathring{b}}
     \newcommand{\acb}{\mathring{{\mathsf{b}}}}

\def\cl{\mathring{l}}
\def\can{\mathring{\an}}
\def\cn{\mathring{n}}
\def\cx{\mathring{x}}
\def\cS{\mathring{S}}

\newcommand{\lz}{\mathring{l}}
    \newcommand{\alz}{\mathring{{\mathsf{l}}}}
\newcommand{\mz}{\mathring{m}}
     \newcommand{\amz}{\mathring{{\mathsf{m}}}}

        \newcommand{\anz}{\mathring{{\mathsf{n}}}}
\newcommand{\mbz}{\mathring{\bar{m}}}
\newcommand{\abmz}{\mathring{\bar{\mathsf{m}}}}
\newcommand{\pz}{\mathring{p}}
    \newcommand{\apz}{\mathring{{\mathsf{p}}}}

\newcommand{\xz}{\mathring{x}}

\def\mr{\mathrm{ref}}

\usepackage{fancyhdr}
\newcommand{\nt}{\nabla_{\!\tau\,}}
\newcommand{\nto}{\mathring{\nabla}_{\!\tau\,}}
\newcommand{\nm}{\nabla_{\!\mu\,}}
\newcommand{\nn}{\nabla_{\!\nu\,}}
\newcommand{\nl}{\nabla_{\!l\,}}

\usepackage{url,hyperref}
\hypersetup{colorlinks,linkcolor={blue!55!black},citecolor={red!50!black},urlcolor={blue!45!black},breaklinks=true}

\begin{document}
	
\title{Conservation laws in post-eikonal ray dynamics}
		
\author{Finnian Gray\orcidlink{0000-0003-0420-4046}}
	\email{finnian.gray@mq.edu.au}
	\affiliation{School of Mathematical and Physical Sciences, Macquarie University, NSW 2109, Australia}
		
\author{Sebastian Murk\orcidlink{0000-0001-7296-0420}}
\email{ sebastian.murk@matfyz.cuni.cz}
\affiliation{Faculty of Mathematics and Physics, Charles University, Ke Karlovu 3, 121 16 Praha 2, Czech Republic}

\author{Daniel R.\ Terno\orcidlink{0000-0002-0779-0100}}
\email{daniel.terno@mq.edu.au}
\affiliation{School of Mathematical and Physical Sciences, Macquarie University, NSW 2109, Australia}

\author{Rama Vadapalli\orcidlink{0000-0001-7470-1342}}
\email{venkataramaraju.vadapalli@students.mq.edu.au}
\affiliation{School of Mathematical and Physical Sciences, Macquarie University, NSW 2109, Australia}
	
\begin{abstract}
We present a detailed analysis of post-eikonal ray dynamics making use of conserved quantities in Schwarzschild spacetimes. These dynamics describe a worldline generated by a spin-optical effective Hamiltonian for circularly polarized massless fields at first post-eikonal order. A helicity parameter accounts for all natural spins. Expanding the conserved quantities self-consistently, we find polarization-dependent effects in light scattering around the Schwarzschild black hole. Interestingly, the reconvergence of these post-eikonal trajectories is polarization independent. For static spherically symmetric spacetimes with $\g_{tt}\g_{rr}=-1$ in areal-radius coordinates, we show that the square of the orbital angular momentum is conserved exactly in our post-eikonal model. As a consequence, the circular photon orbit (light ring) at 3/2 times the Schwarzschild radius cannot exist within this approximation. Lastly, with an eye on extensions to stationary spacetimes, we show that this model has additional conserved quantities in the presence of hidden symmetries.
\end{abstract}

\maketitle
\thispagestyle{fancy}
	
\section{Introduction}

Geometric optics is the leading-order, asymptotically controlled short-wavelength limit of wave propagation. 
Across physics and engineering, the condition that the wavelength is short compared to all other relevant length scales is routinely satisfied: device dimensions, material inhomogeneities, curvature radii, and propagation distances are typically large compared to the wavelength. In this regime, solutions of the Maxwell equations are governed by transport along rays, with phases accumulating rapidly and amplitudes varying slowly. Mathematically, this is equivalent to the motion of fictitious massless point particles carrying polarization vectors~\cite{BW:99,MW:99,MTW:73}.

Practically, the approximation replaces a field problem by ray dynamics and delivers accurate predictions at a fraction of the computational cost. Conceptually, null geodesics are more than light trajectories: they are the primary geometric structures through which causality and global spacetime properties are defined and constrained in classical general relativity~\cite{MTW:73,W:20,C:92}.

Recent work has focused on the first post-eikonal corrections~\cite{FS:11,D:18a,D:18b,OJDR:20,HO:22}.
The exact Maxwell equations have null bicharacteristics~\cite{H:85,BGP:07}, irrespective of the Wentzel--Kramers--Brillouin (WKB) or eikonal approximation: wavefronts and field singularities propagate along null geodesics, which is why the massless-particle picture is so effective.
Systematic post-eikonal corrections modify the field amplitudes propagated along these characteristics, not the characteristics themselves.
By contrast, effective spin-optical Hamiltonians introduce polarization-dependent trajectories that are not Maxwell characteristics.
The physical significance of these trajectories therefore requires independent verification: one must identify a well-defined feature of the Maxwell field---such as a wave-packet  centroid---and establish whether, and to what accuracy, it follows the proposed trajectories \cite{HO:22}.

First post-eikonal order dynamics appears under two names: spin optics~\cite{FS:11,F:20,FK:25} and the spin-Hall effect~\cite{OPJ:19,OJDR:20,HO:22,S:24}, which differ by the choice of the representative worldline (Sec.~\ref{Sec: Model Comp}). The method applies to massless particles of all physical spins  ~\cite{F:20,HO:22,OK:23} which just enter through a helicity/polarization parameter.
Post-eikonal effects have been studied in the context of lensing~\cite{OSZ:23,KAM:24}, scattering in Schwarzschild~\cite{F:20,D:21,F:24} and Kerr~\cite{FS:12,FK:25} spacetimes, and birefringence~\cite{DS:17,MTV:25}.

The conserved quantities for the spin-Hall effect have been studied in Ref.~\cite{AGO:26} and are in complete analogy with those found for massive spinning particles. 
In the massive case these conserved quantities have been recently used to analytically solve the equations in the rotating Kerr black hole spacetime~\cite{SW:25}.
The analogous approach was very recently used to analytically study black hole shadows for the spin-Hall effect~\cite{O:26}.
In this work we will apply our self-consistent worldline model~\cite{GMT:26} which captures the post-eikonal effects to first post-eikonal order to a similar context.
Likewise, we make use of conserved quantities to study post-eikonal effects in Schwarzschild spacetimes and show that the additional conserved quantities in Ref.~\cite{AGO:26} (which appear when the spacetimes have hidden symmetries) carry over to our model.

The paper is outlined as follows.
In Sec.~\ref{s: post eikonal} we present the circular polarization states from the self-dual and anti-self-dual sectors of the Maxwell field, and establish the leading null tetrad and its transport equations. 
We then briefly review the first post-eikonal treatment of Maxwell equations and  construction of the effective Hamiltonian and polarization-dependent ray equation as outlined by Frolov~\cite{F:20}, fixing the notation and conventions used throughout the paper.
In Sec.~\ref{Sec: model}, we incorporate this equation into a self-consistent autonomous dynamical system and present its Lagrangian formulation, referring to Ref.~\cite{GMT:26} for the derivation. In Sec.~\ref{s:killing}, we derive the conservation laws, followed by the discussion of the perturbative solutions in Sec.~\ref{s:pert1} and a comparison with other post-eikonal models in Sec.~\ref{Sec: Model Comp}. 
In Sec.~\ref{Sec: Schwarzschild} we apply these results to the Schwarzschild spacetime, analytically solving  the scattering trajectories and show that, surprisingly,  the magnitude of the orbital angular momentum on its own is exactly conserved.
In Sec.~\ref{sec: Hidden syms} we show that our model possesses extra conserved quantities when the spacetime has hidden symmetries.
We conclude in Sec.~\ref{s: disc}. 
Many computational details are outlined in the appendices.
 
We use the mostly plus signature $(-+++)$, with $\Box\defeq\nabla_\mu\nabla^\mu$. Greek letters denote spacetime indices,
and uppercase Latin letters denote tetrad indices. The {\sf sans serif} font (and bold font for Greek symbols) denotes  vectors. In exterior products, when necessary,  we identify
vectors with their metric-dual covectors and thus use the same notation.
The Levi--Civita tensor is denoted by $\varepsilon_{\mu\nu\rho\lambda}$, with $\varepsilon_{0123}=\sqrt{-\sg}$ in positively oriented coordinates~\cite{MTW:73}. In terms of  the null tetrad of Sec.~\ref{s: post eikonal} it reads $\varepsilon=i\,\al\wedge\am\wedge\bar\am\wedge\an$~\cite{F:20}. The Hodge dual of a two-form is $({}^\star F)_{\mu\nu}\defeq\tfrac12\varepsilon_{\mu\nu\alpha\beta}F^{\alpha\beta}$. We use the phase convention $e^{i\omega S}$ with future-directed $\nabla S$ (Sec.~\ref{s: post eikonal}), which corresponds to the harmonic time dependence $e^{-i\omega t}$. Positive helicity, $\sigma=+1$, corresponds to the self-dual Faraday tensor, ${}^\star\!F^{(+)}=+iF^{(+)}$; in the optics convention this is left-circular polarization~\cite{BW:99}. Reversing the orientation interchanges the self-duality signs. Polarization bases are fixed in the Newton gauge~\cite{BT:11} (Appendix~\ref{App: Newton gauge}). Our curvature convention is $[\nabla_\mu,\nabla_\nu]v^\rho=R^\rho{}_{\lambda\mu\nu}v^\lambda$, with $R_{\mu\nu}=R^\rho{}_{\mu\rho\nu}$. (Anti)symmetrization includes the factor $1/n!$, e.g., $T_{[\mu\nu]}=\tfrac12(T_{\mu\nu}-T_{\nu\mu})$. We use natural units $\hbar=c=G=1$.

\section{Post-eikonal ray dynamics} \label{s: post eikonal}

In this section we describe polarization-dependent propagation of electromagnetic waves on a curved background in terms of fictitious spinning massless particles. As we discussed above, these are related to the motion of suitably defined centroids of sufficiently localized electromagnetic wave packets.

We start with the Maxwell wave equation
\be 
\left(\delta^\mu_\nu\Box-R^\mu_{~\nu}\right)A^\nu=0,   \label{eq:wave}
\ee
in Lorenz gauge $\nabla \cdot \aA=0$, and write the complex vector potential as
\be
\aA(x)=\Avec(x)e^{i\Phi(x)}.
\ee
For the WKB expansion~\cite{MTW:73,BW:99,H:19} we decompose the amplitude as
\be
\eA^\mu=\eA^\mu_{(0)}+\epsilon\eA^\mu_{(1)}
+\epsilon^2\eA^\mu_{(2)}+\ldots
\ee
and write the phase as
\be
\Phi\equiv\omega S,
\ee
where all subleading phase corrections are absorbed into the complex amplitude $\eA^\mu$. 
Here $\omega$ denotes the reference frequency. 
Since we are interested in gravitational effects, the length scale $\ell_\sg$ is set by gravity (i.e., the curvature scale), and the small parameter is defined as
\be
\epsilon\defeq(\omega\ell_\sg)^{-1}\ll1.
\ee
We use $\epsilon$ both as a formal parameter separating successive orders of perturbation theory and as a physically small quantity. 
The relevant choice of $\ell_\sg$ depends on the spacetime and the propagation regime.

The rescaled wave  vector $\ap$,
\be
p_\mu\defeq\frac{1}{\omega}\nabla_\mu\Phi
=\nabla_\mu S, \label{def-q}
\ee
plays an important role in construction of the solutions and definition of the null tetrad.

In this notation the wave equation and the Lorenz condition become
\begin{align}
\ap^2\eA^\mu &-\frac{i}{\omega}\left[2p^\nu\nabla_\nu\eA^\mu
+(\nabla_\nu p^\nu)\eA^\mu\right] \nonumber \\
&-\frac{1}{\omega^2}\left(\Box\eA^\mu-R^\mu{}_\nu\eA^\nu\right)=0, \label{eq:wavA}
\end{align}
and
\be
\ap\cdot\Avec-\frac{i}{\omega}\nabla\cdot\Avec=0, \label{eq:lor}
\ee
respectively.

\subsection{Eikonal approximations}
\label{s:eom}

The leading terms of Eqs.~\eqref{eq:wavA} and \eqref{eq:lor} give
\be
\ap^2\Avec_{(0)}=0,\qquad
\ap\cdot\Avec_{(0)}=0.
\ee
Hence, for a nonzero leading amplitude, $\ap^2=0$. Since $p_\mu=\nabla_\mu S$, we have $p_{\mu;\nu}=p_{\nu;\mu}$, resulting in 
\be
\nabla_{\ap}\ap=\half\nabla\ap^2=0. \label{eq:HJ}
\ee
Thus the integral curves of $\ap$ are affinely parameterized null geodesics.

The null condition is also the Hamilton--Jacobi equation
for massless particles,
\be
H^{(0)}(x,\nabla S)=0,\qquad
H^{(0)}(x,\ap)\defeq\half\ap^2,
\ee
where the factor $1/2$ is conventional.
Local solutions of this partial differential equation (PDE) can be constructed by solving the corresponding Hamiltonian system of ordinary differential equations \cite{A:89}. 
Henceforth, $(\mathring x(\tau),\apz(\tau))$ denotes a solution of these Hamilton equations. 
Its spacetime projection $\mathring x(\tau)$ is a geometric-optics ray, along which $S(\mathring x(\tau))=\mathrm{const}$.

This construction has an exact wave equation counterpart. 
The principal symbol  of the Lorenz-gauge Maxwell wave operator in Eq.~\eqref{eq:wave} is
\be
P^\mu{}_\nu(x,\bm{\xi})
=-\bm{\xi}^2\delta^\mu{}_\nu.
\ee
Its characteristic covectors satisfy $\bm{\xi}^2=0$.
The corresponding bicharacteristics are the integral curves of the Hamiltonian vector field of $\half\bm{\xi}^2$, restricted to the characteristic set.
Their spacetime projections are null geodesics \cite{H:85,BGP:07}.

The geometric-optics rays are therefore spacetime projections of a congruence of these exact null bicharacteristics. 
They are null generators of the constant-phase hypersurfaces $S=\mathrm{const}$, and can be interpreted as trajectories of fictitious massless particles~\cite{BW:99}.

Two useful objects are the expansion of the null geodesic congruence $\varTheta$ and the differential operator $\Da$,
\be
\varTheta\equiv\nabla_\mu p^\mu\qquad
\Da\defeq2\nabla_{\ap}+\varTheta.
\ee
The leading order propagation equation for the amplitude is then
\be
\Da\Avec_{(0)}=0, \label{eq:amp0}
\ee
which completes the equations of geometric optics~\cite{BW:99,MTW:73}. 

This interpretation allows us to consider corrections to the particle dynamics instead of solving for the complete electromagnetic field. 
In particular, the spin-optical construction of Ref.~\cite{F:20} introduces a polarization-dependent effective Hamiltonian. The resulting trajectories are not obtained by simply continuing the WKB iteration to the next order.
We first establish the polarization states and their leading transport equations.

The electromagnetic field $F_{\mu\nu}=2\nabla_{[\mu}A_{\nu]}$ admits a decomposition into self-dual and anti-self-dual components.  
Using the Hodge dual operation   $ ({}^\star F )_{\mu\nu}\defeq\tfrac12\varepsilon_{\mu\nu\alpha\beta}F^{\alpha\beta}$ for a two-form $F$  we define
\be
F^{(\sigma)}
\defeq\frac12(F-i\sigma\,{}^\star F),
\qquad
F=F^{(+)}+F^{(-)},\qquad \sigma=\pm1.
\ee
Since ${}^\star{}^\star F=-F$, a second application of the Hodge operator gives
\be
{}^\star F^{(+)}=+iF^{(+)},\qquad
{}^\star F^{(-)}=-iF^{(-)}.
\ee

For a real electromagnetic field, $F^{(-)}=(F^{(+)})^*$. 
In particular, complex conjugation of the phase factor $e^{i\omega S}$ reverses the wave covector. 
Since we are interested in comparing the two polarizations for a given propagation direction, we use a common future-directed $\ap$ for the two sectors.  

Introduction of the leading field strength
\be
f_{\mu\nu}^{(\sigma)}\defeq 2p_{[\mu}\eA_{(0)\nu]}^{(\sigma)}.
\ee
represents the WKB expansion of the Faraday tensor as
\be
F_{\mu\nu}^{(\sigma)}
=i\omega e^{i\omega S}
\left(f_{\mu\nu}^{(\sigma)}+\cO(\epsilon)\right),
\ee
At leading WKB order the duality property is  inherited by the field strength, ${}^\star f^{(\sigma)}=i\sigma f^{(\sigma)}$ as  
\be
{}^\star\!\left(\ap\wedge\Avec_{(0)}^{(\sigma)}\right)
=i\sigma \ap\wedge\Avec_{(0)}^{(\sigma)},
\ee 

The leading amplitude vectors $\Avec_{(0)}^{(\sigma)}$ are null. 
Indeed, the eikonal and leading Lorenz condition equations, $\ap^2=0$ and $\ap\cdot\Avec_{(0)}^{(\sigma)}=0$, imply
\be
f_{\mu\nu}^{(\sigma)}f^{(\sigma)\mu\nu}=0,
\qquad
f_{\mu\rho}^{(\sigma)}f_\nu^{(\sigma)\rho}
=p_\mu p_\nu
\left(\eA_{(0)}^{(\sigma)}\right)^2. \label{eq-conseq1}
\ee
On the other hand, the definite duality $\sigma$ leads to the
identity
\be
f_{\mu\rho}^{(\sigma)}f_\nu^{(\sigma)\rho}
=\frac14 \g_{\mu\nu}f_{\alpha\beta}^{(\sigma)}
f^{(\sigma)\alpha\beta}
\ee
that forces the second contraction in Eq.~\eqref{eq-conseq1} to vanish. 
Thus the leading polarization amplitudes are complex null vectors.

The notion of three-dimensional transversality and of the two-dimensional polarization plane depends on the four-velocity $\au$ of an observer.
Any leading amplitude satisfying the Lorenz condition is decomposed as
\be
\Avec_{(0)}=\Avec^\perp_{(0)}+\eA_{(0)}^\parallel\ap,\qquad
\eA_{(0)}^\parallel
=\frac{{\au}\cdot\Avec_{(0)}}{\au\cdot \ap},
\ee
where $\Avec^\perp_{(0)}$ is orthogonal to both $\au$ and $\ap$. 
The longitudinal component can be removed by a residual Lorenz-gauge transformation \ at the initial point of each ray.
We  use these transverse representatives \ to construct the initial polarization basis below and then parallel transport its vectors according to Eq.~\eqref{eq:amp}.

The Hermitian norm of a nonzero transverse amplitude is positive. 
For each sector we introduce the magnitude and the normalized complex null direction,
\be
a_\sigma\defeq \sqrt{\Avec_{(0)}^{(\sigma)}
\cdot\Avec_{(0)}^{(\sigma)*}}>0,
\qquad
\mathring{\sf m}^{(\sigma)}
\defeq\frac{\eA_{(0)}^{(\sigma)}}{a_\sigma},
\ee
respectively.

For conjugate polarization representatives in the common propagation direction,
\be
a_-=a_+,\qquad
\mz^{(-)}=\mz{}^{(+)*}.
\ee

The real polarization basis is now obtained from the two eigenpolarizations 
\be
\mathring{\sf e}_1 \defeq\frac{\mathring{\sf m}^{(+)} +\mathring{\sf m}^{(-)}}{\sqrt2},
\qquad
\mathring{\sf e}_2 \defeq\frac{\mathring{\sf m}^{(+)}
-\mathring{\sf m}^{(-)}}{i\sqrt2}.
\ee
This pair of spacelike vectors is orthonormal and orthogonal to ${\ap}$ and ${\au}$. 
With the orientation of Sec.~I, the self-duality of $\ap\wedge\mathring{\sf m}^{(+)}$ implies that $\mathring{\sf e}_1$, $\mathring{\sf e}_2$ and the direction of propagation seen by $\au$ form a right-handed triad.
Conversely, the circular polarization vectors can be written as
\be
\mathring{\sf m}^{(\sigma)}
=\frac{1}{\sqrt2}
\left(\mathring{\sf e}_1
+i\sigma\mathring{\sf e}_2\right).
\ee

The  transport equation \eqref{eq:amp0} propagates the polarization directions and the amplitude independently,
\be
\nabla_{\ap}\mathring{\sf m}^{(\sigma)}=0, \qquad \nabla_{\ap}a_\sigma=-\frac12\varTheta a_\sigma, \label{eq:amp}\qquad
\ee
The wave vector and the two polarizations determine three vectors of
the Newman--Penrose (NP) tetrad~\cite{NP:62,C:92}. 
We set
\be
\mathring{\sf l}\defeq\apz,\qquad
\mathring{\sf m}\defeq\mathring{\sf m}^{(+)},
\qquad
\abmz\defeq\mathring{\sf m}^{(-)}.
\ee
The fourth, real null vector $\mathring{\sf n}$ is introduced algebraically through
\be
\mathring{\sf l}\cdot\mathring{\sf n}=-1,
\qquad
\mathring{\sf n}^2
=\mathring{\sf n}\cdot\mathring{\sf m}
=\mathring{\sf n}\cdot\abmz=0.
\ee

Differentiating the tetrad products and using the leading geodesic and polarization transport equations results in the parallel propagation of the tetrad along the reference geodesic. 
\be
\nabla_{\mathring{\sf l}}\mathring{\sf l}
=\nabla_{\mathring{\sf l}}\mathring{\sf n}
=\nabla_{\mathring{\sf l}}\mathring{\sf m}
=\nabla_{\mathring{\sf l}}\abmz=0.
\ee

\subsection{First post-eikonal approximation}

At the next order the  wave equation and the Lorenz condition result in 
\be
\ap\cdot\Avec_{(1)}
=i\ell_\sg\nabla_\mu\eA_{(0)}^\mu,
\ee
and
\be
\Da\eA_{(1)}^\mu
=i\ell_\sg
\left(\Box\eA_{(0)}^\mu
-R^\mu{}_\nu\eA_{(0)}^\nu\right).
\ee
The equations above determine the first post-eikonal correction to the Maxwell field within the systematic WKB
expansion.
The successive orders of the  WKB equations determine corrections to
the field propagated along the same characteristics and do not modify the characteristics themselves. 
The spin-optical construction takes a different approach.

It introduces polarization-dependent effective dynamics whose solutions
are not characteristics of the Maxwell equation. 
Their physical interpretation requires an independent identification of the feature of an electromagnetic solution that follows such trajectories~\cite{HO:22}.

We  construct the  effective Hamiltonian, following Ref.~\cite{F:20}. 
First we return to the exact wave equation \eqref{eq:wavA} and discard the terms explicitly suppressed by $\omega^{-2}$. 

For either helicity sector, the amplitude is
\be
\Avec^{(\sigma)} =a_\sigma\mathring{\sf m}^{(\sigma)}+\epsilon\Avec_{(1)}^{(\sigma)}+\cO(\epsilon^2),
\quad
\mathring{\sf m}^{(\sigma)*}\!\cdot
\mathring{\sf m}^{(\sigma)}=1.
\ee
We project the truncated vector equation  by contracting it with $\mathring{\sf m}^{(\sigma)*}$. 
The resulting scalar equation at the first WKB order is
\be
\ap^2\left(
a_\sigma+\epsilon\mathring{\sf m}^{(\sigma)*}
\cdot\Avec_{(1)}^{(\sigma)}
\right)
-\frac{i}{\omega}
\mathring{\sf m}^{(\sigma)*}\cdot
\Da\Avec_{(0)}^{(\sigma)}
=\cO(\epsilon^2).
\ee

The coefficient multiplying $\ap^2$ is $a_\sigma[1+\cO(\epsilon)]$, and is nonzero wherever the leading polarization amplitude is nonzero.
We therefore normalize the projected equation by dividing by it. 
Since the derivative term already carries a factor $1/\omega$, we now expand the quotient to leading order, obtaining
\be
\ap^2-\frac{i}{\omega a_\sigma}
\mathring{\sf m}^{(\sigma)*}\cdot
\Da\left(a_\sigma
\mathring{\sf m}^{(\sigma)}\right)
=\cO(\epsilon^2).
\ee
Note that the dependence on $\Avec_{(1)}^{(\sigma)}$ drops out through normalization followed by asymptotic expansion.

We introduce the real one-forms
\be
\rho_\mu^{(\sigma)}
\defeq\nabla_\mu\ln a_\sigma,
\qquad
b_\mu^{(\sigma)}
\defeq i\mathring{\sf m}^{(\sigma) \nu *}
\nabla_\mu\mathring{\sf m}^{(\sigma)}_\nu.
\ee
The latter is the polarization Berry connection \cite{LPT:03}.
Its reality follows from the Hermitian normalization of $\mathring{\sf m}^{(\sigma)}$. 
With these definitions the projected equation becomes
\be
\ap^2-\frac{2}{\omega}\ab^{(\sigma)}\cdot\ap
-\frac{i}{\omega}
\left(2\rho^{(\sigma)}\cdot\ap+\varTheta\right)
=\cO(\epsilon^2).
\ee
Note that on shell each term on the left-hand side is zero, cf.~Eq.~\eqref{eq:amp0}. 
Taking its real part gives
\be
\ap^2-\frac{2}{\omega}\ab^{(\sigma)}\cdot\ap
=\cO(\epsilon^2).
\ee

For the conjugate polarization representatives in the common propagation direction introduced above, we have $\ab^{(-)}=-\ab^{(+)}$.
We select the positive-helicity reference connection $\ab\defeq \ab^{(+)}$, so that $\ab^{(\sigma)}=\sigma \ab$.

To construct an effective particle model we promote the real scalar expression
to a Hamiltonian on phase space, with independent canonical momentum $\ap$. 
To obtain the intended Hamilton equations without additional momentum-derivative terms, the Berry connection must be specified as a spacetime field.
To this end, we use a  solution of the WKB system of Eqs.~\eqref{eq:HJ} and \eqref{eq:amp}.
Its wave covector $\pz_\mu(x)=\nabla_\mu S$ is null, and its polarization field $\mathring{\sf m}(x)$ is parallel transported along the corresponding null geodesic congruence.

The prescribed Berry connection is therefore
\be
\cb_\mu(x)\defeq i\mathring{\bar{m}}_\alpha
\nabla_\mu\mathring{ m}^{\alpha},
\qquad\acb\cdot\apz=0.
\ee
The field $\mathring b$ is fixed independently of the effective particle trajectory.

With the conventional factor $1/2$, the truncated Hamiltonian and its completed-square form are
\be
H_{\sigma,\mathrm{tr}}(x,\ap)
=\half\ap^2-\frac{\sigma}{\omega}\acb\cdot\ap,
\ee
and
\be
H_\sigma(x,\ap)=\half\left(\ap-\frac{\sigma}{\omega}\acb\right)^2
=H_{\sigma,\mathrm{tr}}
+\frac{\acb^2}{2\omega^2},
\ee
respectively. 
The square completion changes the Hamiltonian only at order $\epsilon^2$.

We now derive the equations of motion of the effective particle. 
The canonical  equations are
\be
l^\mu\defeq\dot x^\mu =\frac{\partial H_\sigma}{\partial p_\mu}
=p^\mu-\frac{\sigma}{\omega}\mathring b^\mu,
\ee
and
\begin{align}
\dot p_\mu &=-\half(\partial_\mu \g^{\alpha\beta}) \left(p_\alpha-\frac{\sigma}{\omega}\mathring b_\alpha\right)\left(p_\beta-\frac{\sigma}{\omega}\mathring b_\beta\right)
&+\frac{\sigma}{\omega}l^\nu\partial_\mu\mathring b_\nu,
\end{align}
with the understanding that the terms of the order $1/\omega^2$ are dropped.
The equations are simplified using the covariant derivative along the worldline,
\be
\nt(\cdot):=\frac{d}{d\tau}(\cdot) +  \Gamma^\mu{}_{\nu \rho }l^\rho G^\nu{}_\mu(\cdot)\,,
\ee
expressed using the representation of the diffeomorphism group $G^\mu{}_\nu$ (using the notation of Refs.~\cite{GMT:26,W:11} (see also Appendix~\ref{App: Cov variations}).

Using metric compatibility  the momentum equation becomes
\be
\nabla_\tau p_\mu
=\frac{\sigma}{\omega}
l^\nu\nabla_\mu\mathring b_\nu.
\ee
On the other hand, the definition of the tangent gives
\be
\nabla_\tau p_\mu
=\nabla_\tau l_\mu
+\frac{\sigma}{\omega}
l^\nu\nabla_\nu\mathring b_\mu.
\ee
Combining these relations yields the effective ray equation
\be
\nabla_\tau l^\mu
=\frac{\sigma}{\omega}
\mathring B^\mu{}_\nu l^\nu,
\qquad
\mathring B_{\mu\nu}\defeq
2\nabla_{[\mu}\mathring b_{\nu]}.
\ee
Hence we call $\mathring B$ the field strength or curvature of the Berry connection.

To relate this effective trajectory to geometric optics, we match its initial position and tangent to those of a reference trajectory $(\xz(\tau),\pz(\tau))$:
\be
x^\mu(\tau_0)=\xz^\mu(\tau_0),
\qquad
l^\mu(\tau_0)=\pz^\mu(\xz(\tau_0)).
\ee
According to Eq.~(42), the corresponding initial
canonical momentum is
\be
p_\mu(\tau_0)=\pz_\mu(\xz(\tau_0))
+\frac{\sigma}{\omega}\mathring b_\mu(\xz(\tau_0)).
\ee

The subsequent canonical momentum need not coincide with the reference wave covector. To determine their
difference, define at $x(\tau)$ the momentum variation
\be
\delta p_\mu(\tau)\defeq
p_\mu(\tau)-\pz_\mu(x(\tau)).
\ee
Using the effective momentum equation and
$\nabla_{\apz}\apz=0$, we obtain
\be
\nabla_\tau\delta p_\mu
=-\left(\delta p^\nu
-\frac{\sigma}{\omega}\mathring b^\nu\right)
\nabla_\nu\pz_\mu
+\frac{\sigma}{\omega}
l^\nu\nabla_\mu\mathring b_\nu.
\ee
For smooth background fields, this equation has the perturbative structure
\be
\nabla_\tau\delta p
=\cO(\delta p)+\cO(\epsilon).
\ee
Since $\delta p(\tau_0)=\cO(\epsilon)$, regular perturbative evolution over finite propagation intervals gives
\be
p_\mu(\tau)=\pz_\mu(x(\tau))+\cO(\epsilon),
\qquad
l^\mu=\pz^\mu(x(\tau))+\cO(\epsilon).
\label{lp-bound}
\ee

These estimates follow from matched initial data and regular evolution over finite intervals; they need not hold uniformly at large $\tau$.

The field strength $\mathring B$ can be directly related to the spacetime curvature. 
From its definition,
\be
\begin{aligned}
\mathring B_{\mu\nu}={}& i\mathring{\bar m}_\alpha[\nabla_\mu,\nabla_\nu]\mathring m^\alpha\\
&+i\left[(\nabla_\mu\mathring{\bar m}_\alpha)(\nabla_\nu\mathring m^\alpha)-(\nabla_\nu\mathring{\bar m}_\alpha)(\nabla_\mu\mathring m^\alpha)\right].
\end{aligned}
\ee
Contracting with $\pz^\nu$, the terms in the second line vanish because the leading polarization is parallel transported along the reference geodesics.
The commutator of covariant derivatives therefore gives
\be
\mathring B^\mu{}_\nu\pz^\nu=-iR^\mu{}_{\nu\alpha\beta}\pz^\nu\mathring m^\alpha\mathring{\bar m}^\beta.\label{B-dif}
\ee

As long as Eq.~\eqref{lp-bound} holds, the reference tangent can be replaced by $\al$ within the curvature term at the retained order, since the force already
contains a factor $\omega^{-1}$. Consequently,
\be
\label{eq:frolov-force}
\nabla_\tau l^\mu(\tau)=-\frac{i\sigma}{\omega}R^\mu{}_{\nu\alpha\beta}(x)l^\nu(\tau)\mathring m^\alpha(x)\mathring{\bar m}^\beta(x)
+\cO(\epsilon^2),
\ee
where $x=x(\tau)$. 
This is the propagation equation of Ref.~\cite{F:20}, with the polarization vectors supplied by the eikonal solution.
This is also the MPD-like form of the spin-Hall effect equations~\cite{HO:22}.

To distinguish the two dynamics temporarily, let $x_\sigma(\tau)$ denote the trajectory generated by $H_\sigma$, and $x_F(\tau)$ the trajectory obtained
by treating the curvature-force term in Eq.~\eqref{eq:frolov-force} as an exact propagation law.
Correspondingly, $l_\sigma^\mu\defeq\dot x_\sigma^\mu$ and $l_F^\mu\defeq\dot x_F^\mu$.

Equation~\eqref{eq:frolov-force} shows that the Hamiltonian trajectory satisfies the curvature-force law up to $\cO(\epsilon^2)$ as long as Eq.~\eqref{lp-bound} holds. 
For identical initial positions and tangents, regular evolution over such intervals therefore gives
\begin{equation}
x_F^\mu(\tau)-x_\sigma^\mu(\tau)=\cO(\epsilon^2),
\qquad
l_F^\mu(\tau)-l_\sigma^\mu(\tau)=\cO(\epsilon^2).
\end{equation}
The tangent vectors are compared by parallel transport between the corresponding points.

We now consider the null conditions for the various momenta and tangents. 
The eikonal wave vector satisfies $\apz^2=0$ exactly. 
The effective Hamiltonian is autonomous and therefore is conserved along its trajectories,
\begin{equation}
H_\sigma(x_\sigma(\tau),\ap(\tau))=\mathrm{const}=
\half \al_\sigma^2
\end{equation}
For the matched initial tangents,
\begin{equation}
\al_\sigma^2=\al_\sigma^2(\tau_0)=\apz^2=0.
\end{equation}

The curvature force is orthogonal to $\al_F$, so $\al_F^2$ is also conserved. Since the two trajectories have identical initial tangents,
\begin{equation}
\al_F^2=\al_\sigma^2=0.
\end{equation}
However, the applicability of these exact results is bounded by the truncation order of the underlying equations, i.e., $\cO(\epsilon^2)$.  
Henceforth, we use $\al$ for either effective tangent when their distinction
is irrelevant at the retained order.

The canonical momentum of the Hamiltonian system satisfies
\begin{equation}
\ap^2=
\frac{2\sigma}{\omega}\mathring{\ab}\cdot\ap
-\frac{\mathring{\ab}^2}{\omega^2}
=\cO(\epsilon^2),
\end{equation}
where the last equality follows from Eq.~\eqref{lp-bound} and $\mathring{\ab}\cdot\apz=0$.

\section{The autonomous spin-optics system and its Lagrangian}\label{Sec: model}

We now construct a self-consistent model that describes the post-eikonal dynamics to the retained order.
The effective ray equations involve the polarization fields $\mz(x)$ and $\mbz(x)$ obtained from the leading eikonal solution. 
Through the same order $\epsilon$ they can be replaced by polarization vectors $m(\tau)$ and $\bar m(\tau)$ defined along the effective trajectory.

The eikonal fields satisfy $\nabla_{\apz}\mz=0$.
Consequently, as long as the first-order proximity to the reference congruence established above holds,
\begin{equation}
\nabla_\tau\amz(x(\tau))=(l^\mu-\pz^\mu(x(\tau)))\nabla_\mu\amz=\cO(\epsilon).
\end{equation}
We require the dynamical polarization vectors to have the same initial values and to satisfy yet unspecified transport equations with $\nabla_\tau\am=\cO(\epsilon)$ and $\nabla_\tau\bar \am=\cO(\epsilon)$.
For finite regular propagation intervals, this gives
\begin{equation}
m^\mu(\tau)=\mz^\mu(x(\tau))+\cO(\epsilon),
\qquad
\bar m^\mu(\tau)=\mbz^\mu(x(\tau))+\cO(\epsilon).
\end{equation}
Since the curvature force is already of order $\epsilon$, this replacement changes it only at $\cO(\epsilon^2)$. 
We therefore obtain, through first post-eikonal order,
\begin{align}
& \nt l^\mu=	w^\mu +\cO(\epsilon^2), \\
&  w^\mu\defeq -\frac{\sigma}{\omega}R^\mu_{~\nu\alpha\beta} l^\nu e_{(1)}^\alpha e_{(2)}^\beta = -i \frac{\sigma}{\omega} R^\mu_{~\nu\alpha\beta} l^\nu m^\alpha \bar m^\beta. 	 
	\label{model-F1}
\end{align}

To complete the dynamical system, we specify the propagation of the null tetrad along the accelerated trajectory. 
Following the discussion in Ref.~\cite{F:20}, we impose an analogue of Fermi transport for null frames, with the minimal prescription that the tetrad undergoes no additional rotations beyond those required by the acceleration $\aw$. 
For any tetrad vector $\az$, we prescribe
\begin{equation}
    \nt \az
    =(\aw\cdot \az)\an -(\an\cdot \az)\aw 
    \label{Fermi-prop}
\end{equation}
This transport preserves all tetrad normalization and orthogonality relations and reduces to parallel transport when $\aw=0$.

For the auxiliary null vector and the polarization vectors,
the resulting propagation equations are
\begin{align}
    & \nt \an=- {\varpi}\an,
    \label{n-prop}\\
    & \nt \am=-\kappa\an,\qquad
      \nt \bar{\am}=-\kappa^*\an,
    \label{pol-prop}
\end{align}
where the acceleration parameters are
\begin{align}
     {\varpi}     &\defeq-\aw\cdot\an
    =-i\frac{\sigma}{\omega}     R_{\mu\nu\alpha\beta}     l^\mu n^\nu m^\alpha\bar m^\beta,     \label{F-prop n}\\
    \kappa     &\defeq-\aw\cdot\am     =-i\frac{\sigma}{\omega}     R_{\mu\nu\alpha\beta}     l^\mu m^\nu m^\alpha\bar m^\beta.
    \label{F-prop}
\end{align}
The acceleration can equivalently be decomposed as
\be 
    \nt\al=\aw     = {\varpi}\al     -(\kappa^*\am+\kappa\bar{\am}).
\label{model-F2 l-transport}
\end{equation}

For initially matched tetrads, the transport equations ensure agreement with the parallel-transported eikonal tetrad through zeroth order in $\epsilon$ over finite
regular propagation intervals~\cite{GMT:26}.

Given the dual relations between the bivectors $\al\wedge\an$ and {$\ave_1\wedge\ave_2$}, the acceleration is conveniently represented as
\begin{align}
	\nt l^\mu = \frac{\sigma}{2\omega}R^\mu_{~\nu\alpha\beta} l^\nu \varepsilon^{\alpha\beta\rho\lambda}l_\rho n_\lambda, 
	\label{model-F2}
\end{align}
where $\varepsilon^{\alpha\beta\rho\lambda}$ is the Levi-Civita tensor. 
We refer to the system of Eqs.~\eqref{model-F2} and \eqref{n-prop} as the autonomous spin-optics (ASO) system.
When we refer to certain quantities as ``exact" in what follows without further qualification, it is always to be understood as being obtained from the exact  solution of the system of Eqs.~\eqref{model-F2} and \eqref{n-prop}. 
In {static} spacetimes, to which all explicit examples we present here belong, the initial choice of the polarization and thus the vector $\an$ is fixed by adopting the Newton gauge (see Appendix~\ref{App: Newton gauge}).

This dynamical system may be obtained as the exact Euler--Lagrange equations from the Lagrangian~\cite{GMT:26}
\begin{align}\label{eq: L tot}
	 \eL = \eL_\text{dyn} + \eL_\text{con},
\end{align}
where the simplest form of the dynamical term $\eL_\text{dyn}$ is
\begin{align}\label{eq: L dyn}
	\eL_\text{dyn} = \omega\big(k_\mu l^\mu - \half e(\tau) k_\mu k^\mu\big) - \sigma e_{(1)\mu} \nt e_{(2)}^\mu.
\end{align}
{Here $\ak$ is an auxiliary vector and $e(\tau)$ is a Lagrange multiplier. 
On shell, variation of the dynamical term gives $\ak^2=0$ and $\al=e\ak$, such that $\ak=\al$ when we take $e \equiv1$. 
The constraint term $\eL_\text{con}$ enforces the remaining tetrad conditions and the on-shell vanishing of the multipliers coupled to them, thus preventing contamination of the conserved quantities.

The helicity term $\eL_\text{spin}$ in the Lagrangian can be written using the polarization (or spin) tensor 
\begin{align}
	S^{\mu\nu} \defeq 2 \frac{\partial \eL_\text{spin}}{\partial\Omega_{\mu\nu}} = i \sigma \left(m^\mu \bar{m}^\nu - \bar{m}^\mu m^\nu \right),
	\label{eq:spin.tensor} 
\end{align}
where the spin frame angular velocity $\Omega_{\mu\nu}$ is defined as
\begin{equation}
	\Omega^{\mu\nu} \defeq \eta^{AB} e_A{}^{\mu}\, \nt e_{B}{}^\nu,
	\label{def:Omega.munu}
\end{equation}
or, equivalently,
\begin{equation}
	\Omega_{AB} \defeq  e_{A\mu} e_{B\nu}\, \Omega^{\mu\nu} = e_B{}^{\mu}\, \nt e_{A\mu} ,
	\label{def:Omega.AB}
\end{equation}
where $e_A{}^\mu$ denotes a real orthonormal frame containing the two polarization vectors, and $\eta_{AB}$ is the Minkowski metric.
Then it has the general MPD-type form~\cite{M:1937,P:1951,D:1970,S:15,PLS:15}
\begin{equation}
	\eL_\text{spin} = \half S^{\mu\nu} \Omega_{\mu\nu}. 
\end{equation}

\subsection{Conservation laws and Killing vectors} \label{s:killing}

We assume that $\bm{\xi}$ is a Killing vector field and follow Noether's variational principle to obtain the conserved quantities. 
We find that, despite having the Lagrangian that produces the desired equations of motion exactly, the exact conserved charges contain nonlocal correction terms, while the local expressions are correct only up to the order $\cO(1/\omega)$.

{We use the covariant variations introduced in Ref.~\cite{GMT:26} and summarized in Appendix~\ref{App: Cov variations}. 
The variation $\hat{\Delta}$ corresponds to the worldline displacement generated by $\eta\, \xi^\mu$, while $\delta_x$ varies the frame at fixed worldline. For a residual rotation in the polarization plane, we define $\delta \theta \defeq e_{(1)\mu} \delta_x e_{(2)}^\mu$ and $\delta \dot{\theta} \defeq d(\delta\theta)/d\tau$. 
The helicity term then varies as
\begin{equation}
	- (\hat{\Delta} + \delta_x) \eL_\text{spin} = \sigma \delta \dot{\theta} + \eta \sigma R_{\mu\nu\lambda\rho} e_{(1)}^\mu e_{(2)}^\nu \xi^\lambda l^\rho,
\end{equation}
where $\eta$ is the infinitesimal parameter. 
The Killing-generated frame rotation is $\delta_\xi \theta_{\mu\nu} = \eta\, \nm \xi_\nu$. 
Projecting it onto the polarization plane gives
\begin{equation}
	\delta\theta_\xi = -\eta\, e_{(1)}^\mu e_{(2)}^\nu \nm \xi_\nu = - \frac{\eta}{2\sigma} S^{\mu\nu} \xi_{\nu;\mu}.
\end{equation}

However, while the curvature term is cancelled, a residual term which is not a total time derivative remains:
\begin{equation}
	\delta_\xi \eL = - \frac{\eta}{2} \big(\nt S^{\mu\nu}\big) \nm \xi_\nu = \eta n^\mu S^{\nu\alpha} w_\alpha \nm \xi_\nu \eqdef \eta X_\xi.
\end{equation}

This can be directly seen by using the equations of motion. Taking Eq.~\eqref{model-F1} and the Killing identity 
\begin{equation}
	\nm\! \nn \xi^\rho = R^\rho{}_{\nu\mu\sigma}\, \xi^\sigma.
	\label{eq:KillingId}
\end{equation}
we obtain
\begin{equation}
	\frac{d}{d\tau} \left( \omega l_\mu \xi^\mu + \half S^{\mu\nu} \nm \xi_\nu \right)
	= \half \big(\nt S^{\mu\nu}\big) \nm \xi_\nu = -X_\xi.
\end{equation}
Therefore, the exact (but nonlocal) form of the conserved charge is
\begin{equation}
	Q_\xi = \omega l_\mu \xi^\mu + \half S^{\mu\nu} \nm \xi_\nu + \int_{\tau_0}^\tau\! X_\xi(\tau')\, d\tau' = \text{const}. 
	\label{exact-charge}
\end{equation}

However, given the origin of the equations in the WKB expansion to order $\cO(\omega^{-1})$, we do have a usable conservation law:
\begin{equation}
	Q_\xi^{(1)} \defeq \omega l_\mu \xi^\mu + \half S^{\mu\nu} \nm \xi_\nu = \text{const} + \cO(\omega^{-1}). 
	\label{q-kil}
\end{equation}
In the pole--dipole MPD equations~\cite{H:12} the charge $Q^{(1)}_\xi$ is exactly conserved, at the cost of a momentum that is no longer aligned with the velocity. The spin-Hall equations of Sec.~\ref{Sec: Model Comp}, like our model, are first-order reductions~\cite{HO:22}.

{For the Schwarzschild trajectories examined in Appendix~\ref{App: Model validity}, the nonlocal corrections $\int_{\tau_0}^\tau\! X_\xi(\tau')\,d\tau'$ either vanish or remain negligible compared with the local charges. 
Thus Eq.~\eqref{q-kil} provides an accurate approximate conservation law for those trajectories. 
We now proceed by introducing the perturbative solutions.

\subsection{Perturbative expansion}\label{s:pert1}

The technical difficulty of solving the system of Eqs.~\eqref{model-F2} and \eqref{n-prop} is its nonlinear nature, which requires some caution even in numerical calculations. 
Therefore, the goal of our perturbative treatment is to  replace the nonlinear equations by a linear system with coefficients determined by a known reference solution. 
Conservation laws are then expected to reduce the order of the system and, ideally, reduce the (approximate) problem of finding corrections to the reference trajectory to integration. 
This kind of approach is used throughout the MPD literature on massive spinning particles see in particular~\cite{SW:25} and recently for the spin-Hall system~\cite{O:26} where their respective linear system have been solved by a particular shift of the worldline.

Our method is slightly different; as a natural choice we perturb about a geodesic trajectory with the same initial data,
\begin{equation}
	x^\mu = \cx^\mu + \epsilon x^\mu_1+\cO(\epsilon^2), \label{x-pert}
\end{equation}
where again the small parameter $\epsilon=1/(\omega {\ell_\sg})$ 
is set by the reference frequency $\omega$ and the typical gravitational length scale $\ell_\sg$.  
The hierarchy of approximations used throughout this work is summarized in Appendix~\ref{App: Hierarchy of approximations}. 
In the Schwarzschild spacetime, a natural identification is $\ell_\sg=r_\sg$, where $r_\sg$ is the Schwarzschild radius. 
Note that $\ax_1$ is the deviation vector~\cite{PPV:11}.
Then the two vectors 
\be
\lz^\mu\defeq\frac{d\xz^\mu}{d\tau}, \qquad l_1^\mu\defeq \nto x_1^\mu,
\ee
are defined at $\xz(\tau)$. Here the covariant derivative is taken along the reference geodesic worldline,  $\cx^\mu(\tau)$,  which, e.g., acts on a vector $\az$ as  
\be
\nto z^\mu:=\frac{d z^\mu}{d\tau}  +  \Gamma^\mu{}_{\nu \rho }\,\cl^\rho\, z^\nu\,.
\ee
and the fields are evaluated at $\xz(\tau)$. By construction $\cal$ is tangent to the reference geodesic and satisfies
\begin{equation}
	\nto\cal = 0.
	\label{geo-l}
\end{equation}
 
The three tangents are related via
\begin{equation}
	\dot x^\mu \eqdef l^\mu \backsimeq \cl^\mu + \epsilon l_1^\mu + \cO(\epsilon^2),
	\label{l-pert}
\end{equation}
where $\backsimeq$ denotes identification of tangent vectors by the parallel propagator~\cite{PPV:11}. 

Similarly, the auxiliary null vectors are related as
\begin{equation}
	n^\mu \backsimeq \cn^\mu + \epsilon n_1^\mu + \cO(\epsilon^2),
	\label{n-pert}
\end{equation}
where $\can$ is parallel transported along the reference geodesic:
\begin{equation}
	\nto \cn^\mu 
	= 0.
\end{equation}
}
For the motion of our post-eikonal photon model we do not need the trajectory for any of the vectors $\{\an,\am,\bar\am\}$ beyond the leading order.

Substituting these expansions into Eq.~\eqref{model-F2} and retaining terms to first order in $\epsilon$ gives
\begin{equation}
	\begin{aligned}
		\ddot{x}_1^\mu
		& + 2 \Gamma^\mu_{\alpha\beta} \cl^\alpha\dot x_1^\beta + (\partial_\gamma \Gamma^\mu_{\alpha\beta})
		\cl^\alpha \cl^\beta x_1^\gamma \\
		&= \half{\sigma\ell_\sg} R^\mu{}_{\nu\alpha\beta} \varepsilon^{\alpha\beta\rho\lambda} \cl^\nu \cl_\rho \cn_\lambda. \label{eq:mtv}
	\end{aligned}
\end{equation}
This is the sourced geodesic deviation equation, which in covariant form is
\begin{equation}
\nabla_\tau^2 {x}_1^\mu
= R^\mu{}_{\nu\alpha\beta} \cl^\nu
\left( \half{\sigma\ell_\sg}\varepsilon^{\alpha\beta\rho\lambda}  \cl_\rho \cn_\lambda+ \cl^\alpha  {x}_1^\beta\right).
\end{equation}

This perturbation theory breaks down when the expansion in Eq.~\eqref{x-pert} loses its perturbative ordering, which may occur in the vicinity of the photon sphere (even though the model itself may still be valid). 
In principle, one could consider a secular expansion
\begin{equation}
	x^\mu = x^\mu_\mr + \epsilon x^\mu_1,
\end{equation}
where some of the reference coordinates $x^\mu_\mr$ may differ by $\cO(1)$ from the original geodesic values, and the reference tangent $l_\mr^\mu \defeq dx_\mr^\mu/d\tau$ is assumed to satisfy
\begin{equation}
	\nt l_\mr^\mu = \cO(\epsilon^2).
\end{equation}
However, one possible obstruction to obtaining a useful expansion of this kind, yielding a linear system for $l_1^\mu$, is the need to preserve exact conservation laws for quantities such as $L^2$. 
This issue is illustrated in Sec.~\ref{s:obstruct}.

Rather than seeking a solution to the sourced geodesic deviation equation we make use of the approximately conserved charges of Sec.~\ref{s:killing}.
Expanding these around the background geodesic yields the useful local form:
\begin{equation}
	\begin{aligned}
		Q_\xi^{(1)} &= \omega \cl^\mu\xi_\mu + \frac{1}{\ell_\sg} \big(\xi_\mu \nabla_\tau x_1^\mu + x_1^\nu \cl^\mu \nabla_\nu \xi_\mu\big) \\
		& \quad + \half \mathring{S}^{\mu\nu} \nm \xi_\nu
		= \text{const} + \cO(\omega^{-1}),
	\end{aligned}
	\label{Q-1}
\end{equation}
where the spin tensor $\mathring{S}^{\mu\nu}$ is built from the polarization vectors parallel transported along the reference geodesic. 
An illustration is provided in Sec.~\ref{sec:conserved-quantities}.

\subsection{Comparison between different post-eikonal models}
\label{Sec: Model Comp}

In this subsection, we show how, for a suitable choice of observers, the equations of Refs.~\cite{OJDR:20,HO:22} for uncharged massless wave packets reduce to the system of Ref.~\cite{F:20} at first post-eikonal order. 
A similar discussion is given  in Ref.~\cite{HO:22} but we include and expand on it here for completeness.
The key point is that at first post-eikonal order all of these models agree up to a choice of reference worldline for the centroid of the wave packet/post-eikonal photon or equivalently a choice of observer who measures it.

For a massless field that is uncharged, or propagates in the absence of a background electromagnetic field, the spin-Hall equations~\cite{OJDR:20,HO:22} may be written as
\begin{align}
	& \dot{X}^\mu = P^\mu + \frac{1}{P\!\cdot t}\, \mathcal{S}^{\mu\alpha} P^\nu \nn t_\alpha ,\\ 
	& \dot{X}^\nu \nn P^\mu = - \frac{1}{2} R^\mu{}_{\nu\alpha\beta} P^\nu \mathcal{S}^{\alpha\beta},
\end{align}
where $X^\mu(\tau)$ is the centroid worldline and $P_\mu$ its momentum, the counterpart of the canonical momentum $p_\mu$ of Sec.~\ref{s: post eikonal}.

The timelike vector field $t^\mu$ specifies the observer used to define the wave-packet centroid and, for electromagnetic waves,%
\footnote{\label{fn: comp}{In our conventions the corresponding expression of the spin tensor in terms of the polarisation fields in Eq.~\ref{eq:spin.tensor} is $\mathcal{S}^{\alpha\beta}=2i\sigma\,m^{[\alpha}\bar m^{\beta]}/\omega$.  This differs by a minus sign from \cite{AGO:26,HO:22} which we think is due to different Levi-Civita conventions.}}
\begin{equation}
	\mathcal{S}^{\alpha\beta} = \frac{\sigma}{\omega}\, \frac{\varepsilon^{\alpha\beta\rho\lambda} P_\rho t_\lambda} {P\!\cdot t}.
\end{equation}
In this model $t^\mu=t^\mu(x^\mu(\tau))$ is considered to be entirely external, meaning that it only depends on the worldline $x^\mu(\tau)$ and not the momentum $P^\mu$.
However, if this is relaxed the equations of motion do not change, but their Lagrangian/Poisson structure in Refs.~\cite{OJDR:20,AGO:26} will.
This  observation allows us to make the comparison with the model of Ref.~\cite{F:20}.

Along a ray of this model, choose the centroid observer
\begin{equation}\label{eq: t def}
	t^\mu = \frac{1}{\sqrt{2}} (l^\mu+n^\mu), \qquad 
	P^\mu = l^\mu + \cO(\omega^{-2}).
\end{equation}
Since {$\al \cdot \an = -1$}, this gives
\begin{equation}
	\mathcal{S}^{\alpha\beta} = - \frac{\sigma}{\omega} \varepsilon^{\alpha\beta\rho\lambda} l_\rho n_\lambda ,
\end{equation}
and hence
\begin{equation}
	\dot{X}^\nu\nabla_\nu P^\mu = \frac{\sigma}{2\omega} R^\mu{}_{\nu\alpha\beta} l^\nu \varepsilon^{\alpha\beta\rho\lambda} l_\rho n_\lambda ,
\end{equation}
which is precisely Eq.~\eqref{model-F2}.
Notice that Eq.~\eqref{eq: t def} implicitly links $t^\mu$ and $P^\mu$, thus the Lagrangian structure of the model of Ref.~\cite{F:20} does not immediately relate to that of the spin-Hall model~\cite{OJDR:20,HO:22}.

Nevertheless, the position equation is consistent to the same order. 
Along such a ray, $\nl \equiv l^\nu \nn = \nt$, and using either the condition $\nl\an=0$ adopted in Ref.~\cite{F:20} or Eq.~\eqref{n-prop}, $\nl\an=-\varpi\an$, in the expansion
\begin{equation}
	\nl t^\mu = \frac{1}{\sqrt{2}}( \nl l^\mu +\nl n^\mu) = \cO(\omega^{-1}),
\end{equation}
while $\mathcal{S}^{\mu\nu} = \cO(\omega^{-1})$. 
The two prescriptions differ by a term of order $\omega^{-1}$ in $\nl\an$. Since the force already carries a factor $\omega^{-1}$, they change the trajectory only at $\cO(\epsilon^2)$, beyond the accuracy of the model.
The correction to $\dot{X}^\mu=P^\mu$ is therefore $\cO(\omega^{-2})$, beyond the accuracy of the first post-eikonal equations. 
Thus the spin-Hall centroid, with this choice of $t^\mu$, and the ray of Ref.~\cite{F:20} coincide through $\cO(\omega^{-1})$, i.e., up to corrections of $\cO(\omega^{-2})$.

Reference~\cite{FS:24} shows that Eq.~\eqref{model-F2} describes both electromagnetic and gravitational waves on a vacuum background. 
The same uncharged ray equations also describe massless Dirac wave packets~\cite{OK:23}: the helicity takes the values $\sigma = \pm1, \pm2, \pm \tfrac{1}{2}$ for electromagnetic, gravitational, and massless Dirac waves, respectively. 
See also Ref.~\cite{OJDR:20} for the gravitational version of the spin-Hall effect with similar helicity statements.
The reduction established above therefore extends our analysis to massless Dirac fields at first post-eikonal order after the corresponding change of helicity. 
For charged massless Dirac fields, this extension applies only in the absence of a background electromagnetic field, since otherwise additional Lorentz-force and electromagnetic dipole terms are present~\cite{OK:23}.

\section{Schwarzschild spacetime examples} \label{Sec: Schwarzschild}

We illustrate the general results of Sec.~\ref{Sec: model} by examples of motion in the Schwarzschild metric,  whose line element reads
\be
ds^2=-f(r) dt^2+\frac{dr^2}{f(r)} +r^2(d\theta^2+\sin^2\theta d\phi^2)\,, \label{eq: SSS metric}
\ee
where
\begin{equation}
	f=1-\frac{r_\sg}{r}, \qquad f'=\frac{df}{dr}=\frac{r_\sg}{r^2},
\end{equation}
We also consider metrics of the form~\eqref{eq: SSS metric} with arbitrary $f(r)$.

The three conditions $\al^2=\an^2=0$ and $\al\cdot\an=-1$ leave five independent initial components of $\al$ and $\an$. In the Schwarzschild spacetime, for any initial choice of the null tetrad, the propagation equations~\eqref{model-F2} have the explicit form
\begin{align}
	\nt l^t &= \dot{l}^t + \frac{f'}{f} l^t l^r =  -\frac{3 \sigma r f'}{2 \omega f} \Delta l^r \sin\theta \\
	\nt l^r &= \dot{l}^r + \half f f'(l^t)^2 - \frac{f'}{2f}(l^r)^2 - rf [(l^\theta)^2 + \sin^2\theta (l^\phi)^2] \nonumber \\
	& = -\frac{3 \sigma r f f'}{2 \omega} \Delta l^t \sin\theta \label{dl-r} \\
	\nt l^\theta &= {\dot{l}^\theta} + \frac{2}{r} l^r l^\theta - \sin\theta \cos\theta (l^\phi)^2 = {\frac{3 \sigma f'}{2 \omega r}} \Xi l^\phi \sin\theta \label{dl-theta} \\
	\nt l^\phi &= {\dot{l}^\phi} + \frac{2}{r} l^r {l^\phi} + 2\cot\theta l^\theta l^\phi = {-\frac{3\sigma f'}{2\omega r \sin\theta}} \Xi l^\theta, \label{dl-phi}
\end{align}
where
\begin{align}
	& \Delta \defeq l^\theta n^\phi - l^\phi n^\theta, \\
	& \Xi \defeq  l^t n^r - l^r n^t.
\end{align}
A judicious coordinate and gauge choice simplifies the calculations. Appendix~\ref{App: Newton gauge} supplies components of the tangent to  equatorial null geodesics normalized by setting the conserved energy $E=1$ and parameterized by the reduced angular momentum $\ell\defeq L_z/E$, as well as three other tetrad vectors. They are chosen locally using the Newton gauge construction~\cite{BT:11}; a null rotation (Appendix~\ref{App: Newton gauge}) then makes the tetrad parallel propagated along the geodesic~\cite{MTV:25}. The tetrad of Ref.~\cite{MTV:25} differs by $\mathring{\sf e}_1\to-\mathring{\sf e}_1$, so its helicity label is the negative of ours. The equations of motion are invariant under $(\sigma,e_{(1)})\to(-\sigma,-e_{(1)})$, and the results of Ref.~\cite{MTV:25} carry over after this relabelling.

The acceleration component $\varpi=-\aw\cdot\an$ of Eq.~\eqref{F-prop n} is given by
\begin{align}
	\varpi &= f n^t w^t - \frac{n^r w^r}{f} - r^2 n^\theta w^\theta - r^2 \sin^2\theta\, n^\phi w^\phi \nonumber \\
	&= \frac{3\sigma r f'}{2\omega}\sin\theta \Big[ \Delta(l^t n^r-l^r n^t) + \Xi(l^\theta n^\phi-l^\phi n^\theta) \Big] \nonumber \\
	&= \frac{3\sigma r f'}{\omega}\, \Xi\Delta\sin\theta,
\end{align}
which does not vanish identically. For example, using explicit expressions for the geodesic trajectories in the equatorial plane~\cite{C:92, MTV:25} $\varpi\sim\cO(\epsilon^2)$.

For any static spherically symmetric metric there are four Killing vectors. 
One generates time translations, $\bm{\xi}_t=\pad_t$, and  three generate rotations, 
\begin{align}
&\bxi_z=\pad_\phi,\\
&\bxi_x=-\sin\phi \pad_\theta -\cot\theta\cos\phi \pad_\phi, \\
&\bxi_y=\cos\phi \pad_\theta -\cot\theta\sin\phi \pad_\phi.
\end{align}
These are used to obtain the conserved quantities $Q_{\bm{\xi}}$.

Eq.~\eqref{model-F2} completed to an autonomous system is straightforwardly solvable numerically. In the regime $b:=\ell/r_\sg\gg 1$  solutions can be obtained analytically by iteratively solving a nested family of first-order ordinary differential equations. However, using conserved quantities as described in Sec.~\ref{s:pert1} makes it possible to improve precision and extend the analytic results to the neighborhood of the photon sphere at $r_\circ=\tfrac{3}{2}r_\sg$.

In the Schwarzschild scattering scenario, null geodesics with impact parameters $b>b_{\mathrm{cr}}=3\sqrt{3}/2$ reach a periastron outside the photon sphere at $r_\circ$ and escape to infinity, possibly making several loops around~\cite{C:92}. The spin-curvature coupling produces helicity-dependent deviations from the original orbital plane. Remarkably, the trajectories reach a maximum polar displacement close to the periastron radius, then return to the equatorial plane, where the opposite-helicity rays reconverge,  cross it and escape with generally nonzero asymptotic polar displacements. In Sec.~\ref{sec:conserved-quantities} we use the $\cO(\epsilon)$-conserved quantities $Q_{\bm{\xi}}^{(1)}$ to obtain improved analytic estimates for various orbital characteristics, and describe qualitatively new features of motion for $b\gtrsim b_{\mathrm{cr}}$.
 
In Sec.~\ref{ss:L2} we show that the square of the orbital angular momentum is exactly conserved within the model dynamical system of Eqs.~\eqref{model-F2} and \eqref{n-prop} for an arbitrary metric function $f(r)$. This conservation allows us to make some general conclusions about the motion in the vicinity of the photon sphere.

\subsection{Use of conserved quantities} \label{sec:conserved-quantities}

We illustrate the use of conserved quantities in the scattering scenario of Ref.~\cite{MTV:25}.

For a scattering trajectory, starting at $r_\rin\to \infty$ we set
\begin{align}
&\theta_\rin=\frac{\pi}{2}, \qquad \dot\theta_\rin=0, \\
& \phi_\rin=0, \qquad \dot\phi_\rin=\frac{\ell}{r_\rin^2}\to 0.
\end{align}

On the reference equatorial geodesic, only the polar component $w^\theta$ of the spin-curvature force is nonzero. 
Reflection symmetry ensures that the equations for the remaining first-order corrections are homogeneous. 
With the initial position and tangent matched to the reference geodesic ($\ax_1(\tau_0)=0, \al_1(\tau_0)=0$), these corrections vanish. 
Thus Eq.~\eqref{eq:mtv} implies that $t(\tau)=\mathring{t}(\tau)$, $r(\tau)=\mathring r(\tau)$, and $\phi(\tau)=\mathring\phi(\tau)$ through first order in $\epsilon$, and the coordinate components of $\al$  (compare with $\alz$ of Appendix~\ref{App: Newton gauge}) are
\be
l^\mu=\left(\frac{1}{f},p,\dot\vartheta,\frac{\ell}{r^2}\right) ,
\ee
where $\vartheta\defeq\theta-\half \pi$ and $p=\mp(1-f\ell^2/r^2)^{1/2}$.

We then calculate the conserved quantities $Q^{(1)}_{\bm{\xi}}$ using directly Eq.~\eqref{q-kil}. 
A more formal approach that is based on Eq.~\eqref{Q-1} results in identical expressions. 
The non-zero leading-order spin tensor components that enter the rotational charges are then
\begin{align}
&\cS^{r\theta}=\sigma\left(\frac{\ell f}{r^2}+\frac{\sqrt{2}a p}{r}\right) =-\cS^{ \theta r}\\
&\cS^{\theta\phi}=\sigma\left(\frac{p}{r^2}-\frac{\sqrt{2}a \ell }{r^3}\right)=-\cS^{\phi\theta}, \label{spin_tensor}
\end{align}
where the function $a\big(r(\tau)\big)$ is given in Appendix~\ref{App: Newton gauge}.
Using the above initial conditions at $r_\rin\to\infty$ we find through the order $\epsilon$  the 
 conserved charges
\be
Q_t^{(1)}=-\omega,\quad Q_x^{(1)}=-\sigma,\quad Q_y^{(1)}=0, \quad Q_z^{(1)}=\omega\ell\,.
\ee}
At a generic affine parameter $\tau$ on the trajectory these quantities evaluate to
\begin{align}
& Q_t^{(1)}=-\omega fl^t \\
&Q_x^{(1)}\mathrel{=}-\omega r^2\dot \vartheta \sin\phi +\omega\ell\vartheta\cos\phi-r\sin\phi\cS^{r\theta}+r^2\cos\phi \cS^{\theta\phi}, \\
&Q_y^{(1)}=\omega r^2\dot \vartheta \cos\phi +\omega\ell\vartheta\sin\phi+r\cos\phi\cS^{r\theta}+r^2\sin\phi \cS^{\theta\phi}, \\
& Q_z^{(1)}=\omega r^2\sin^2\theta\dot\phi.
\end{align}
We stress again that these quantities are derived with the order-$\omega^{-1}$ model of Eqs.~\eqref{n-prop} and \eqref{model-F2} and  {are} conserved within this order as long as a nonlocal term in Eq.
\eqref{exact-charge}} {is} of a higher order. 

\subsubsection{Deviation from the equatorial plane}

Combining $Q_x^{(1)}$ and $Q_y^{(1)}$ results in a pair of equations
\begin{align}
-\sin\phi Q_x^{(1)}+\cos\phi Q_y^{(1)}&=\sigma\sin\phi=\omega r^2\dot\vartheta +r \cS^{r\theta}, \label{heq1}\\
\cos\phi Q_x^{(1)}+\sin\phi Q_y^{(1)}&=-\sigma\cos\phi=\omega\ell\vartheta+r^2\cS^{\theta\phi}.
\label{heq2}
\end{align}
In this scenario the presence of the conserved quantities not only reduced the order of the differential equation, but in fact turned determination of $\vartheta$ into an algebraic problem, with Eq.~\eqref{heq1} being a consequence of Eq.~\eqref{heq2}.

For arbitrary initial data the same construction holds. For a trajectory that starts on the reference geodesic at a finite radius $r_\rin$, with $\theta_\rin=\pi/2$, $\dot\theta_\rin=0$, $\phi_\rin=0$ and $a_\rin=0$, the rotational charges are $Q_x^{(1)}=\sigma p(r_\rin)$ and $Q_y^{(1)}=\sigma\ell f(r_\rin)/r_\rin$, and
\be
\begin{aligned}
\omega r^2\dot\vartheta&=-\sigma\Big(\frac{\ell f}{r}+\sqrt2\,a\,p\Big)+Q_y^{(1)}\cos\phi-Q_x^{(1)}\sin\phi,\\
\omega\ell\vartheta&=-\sigma\Big(p-\frac{\sqrt2\,a\ell}{r}\Big)+Q_y^{(1)}\sin\phi+Q_x^{(1)}\cos\phi .
\end{aligned}
\ee
The corrections depend on whether the starting point lies on the ingoing or the outgoing branch, through the sign of $p(r_\rin)$. For $r_\rin\to\infty$ on the ingoing branch, $Q_x^{(1)}\to-\sigma$ and $Q_y^{(1)}\to0$, and Eqs.~\eqref{vartheta dot} and \eqref{vartheta} are recovered.

In a more explicit form we have
\begin{align}
&\omega r^2\dot\vartheta=-\sigma\left(\frac{\ell f}{r}+\sqrt{2}a p-\sin\phi\right), \label{vartheta dot}\\
&\vartheta=-\frac{\sigma}{\omega\ell}\left(\cos\phi+p-\frac{\sqrt{2}a\ell}{r}\right), \label{vartheta} 
\end{align}
while the outgoing polar angle $\vartheta_{(\infty)}$ for $r_\rou\to\infty$ is given by
\be
\vartheta_{(\infty)}=-\frac{\sigma}{\omega\ell}\left(1+\cos\phi_{(\infty)}\right) \label{vartheta Infy}
\ee 
where the asymptotic value of $\phi_{(\infty)}$ is a standard result of the geodesic motion~\cite{C:92}.

The evolution of $\vartheta$ for trajectories corresponding to  various periastron values $r_\mathrm{min}$  is plotted in Fig.~\ref{fig:vartheta.plots}. In Appendix~\ref{App: Conserved vs $b_3=0$}, we show that in the far-field regime Eqs.~\eqref{vartheta dot}, \eqref{vartheta} and \eqref{vartheta Infy} agree with our previous analytical calculations (under a far-field approximation) in Ref.~\cite{MTV:25} {in the leading $b^{-3}$ scaling of $\vartheta_{(\infty)}$, although the precise coefficients differ (Table~\ref{tab:$b_3$ comparison})}.
In Appendix~\ref{App: Model validity}, we further show that Eqs.~\eqref{vartheta dot}, \eqref{vartheta} and \eqref{vartheta Infy} are the first-order results the ASO system would reproduce.

\begin{figure}[!htbp]
	\centering
	\includegraphics[width=.95\linewidth]{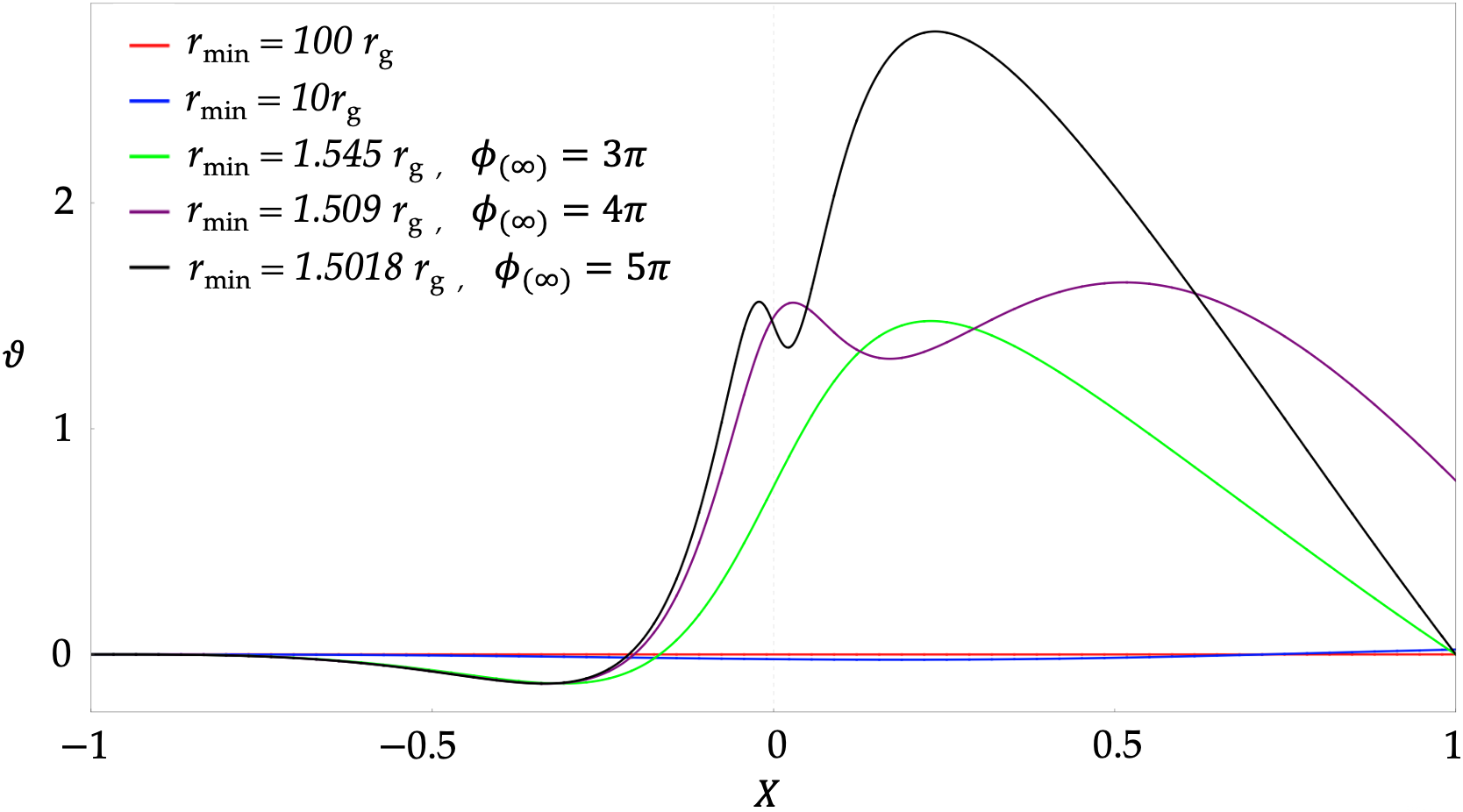}
\caption{Plots of $\vartheta$ for trajectories with
$r_\mathrm{min}=100\,r_\sg,\ 10\,r_\sg$, and those 
corresponding to $\phi_{(\infty)}=3\pi,4\pi,5\pi$.
All curves are evaluated with $\sigma=-1$ and
$\Omega\defeq\omega r_\sg=1$.
The factor $1+\cos\phi_{(\infty)}$ governing the
asymptotic polar deviation (see Eq.~\eqref{vartheta Infy})
is maximal when $\phi_{(\infty)}=2n\pi$ and vanishes
when $\phi_{(\infty)}=(2n+1)\pi$, for
$n\geq1$.
The normalized orbital parameter
$X\equiv(\chi-\pi)/(\pi-\chi_{\mathrm{in}})$
is defined using
$r(\chi)=\tfrac{4r_\mathrm{min}r_\sg}
{4r_\sg-(3r_\sg+\sqrt{(r_\mathrm{min}-r_\sg)(r_\mathrm{min}+3r_\sg)}-r_\mathrm{min})(1+\cos\chi)}$ and $\chi_{\mathrm{in}}$ denoting the value of $\chi$
at ingoing infinity.}
	\label{fig:vartheta.plots}
\end{figure}

We now introduce the additional far-field approximation $b \equiv \ell/r_\sg \gg 1$ in order to evaluate the extrema of the trajectory; its place in the hierarchy of approximations is summarized in Appendix~\ref{App: Hierarchy of approximations}. 
Using the expansion given in Appendix~\ref{App: Analysis of null geodesics},
\be
p=-\cos\phi-\frac{r_\sg}{\ell}(1-\cos\phi)\sin\phi+\cO(b^{-2})
\ee
and
\be
a\big(r(\phi)\big)=-\frac{1}{2\sqrt{2}b}(1-\cos\phi)+\cO(b^{-2}).
\ee
As a result the condition $\dot\vartheta=0$ becomes
\be
0\approx\frac{1}{2b}(2\cos\phi+1)(\cos\phi-1)+\cO(b^{-2}). 
\ee
Hence the location of the maximal polar deviation is
\be
\phi_\mathrm{max}=\frac{2\pi}{3}+\cO(b^{-1}).
\ee
As $u(2\pi/3)=\sqrt{3}/2$, the corresponding radius is
\be
r_\mathrm{max}=\frac{2\ell}{\sqrt{3}}+\cO(r_\sg).
\ee
Finally
\be
{|\vartheta_\mathrm{max}|}=\frac{3\sqrt{3}}{8}\frac{r_\sg}{\omega\ell^2}+\cO\left(\frac{r_\sg^2}{\omega \ell^3}\right),
\ee
In other words the maximal polar deviation is of the order $\epsilon/b^2$.

In this regime the periastron occurs at
\be
r_\mathrm{min}=\ell-\frac{r_\sg}{2}+{\cO}\left(\frac{r_\sg^2}{\ell}\right).
\ee
Hence
\be
\frac{r_\mathrm{max}}{r_\mathrm{min}}=\frac{2}{\sqrt{3}}+\cO(b^{-1})\approx 1.15,
\ee
a value previously obtained numerically in Ref.~\cite{MTV:25}.

\subsubsection{Reconvergence points}

An interesting characteristic of the spin-optics corrections is that, for trajectories starting at $r\to\infty$, the rays return to their geometric-optics counterparts at one point, and for some trajectories also become parallel to them at outgoing infinity. Rays of opposite helicity are mirror images of each other under reflection in the equatorial plane, so they cross it at the same points; this holds exactly within the ASO model. That these points are independent of the frequency and lie on the corresponding geodesic holds to first post-eikonal order, the order of validity of the model. For trajectories from incoming infinity there is exactly one such reconvergence point at finite $r$, located in $\pi/2<\phi_\mathrm{rec}<\sqrt3\,\pi$, and a second, angular one at outgoing infinity if and only if $\phi_{(\infty)}=(2n+1)\pi$ (Appendix~\ref{App: Analysis of null geodesics}).

\begin{figure}[!htbp]
	\centering
	\includegraphics[width=.95\linewidth]{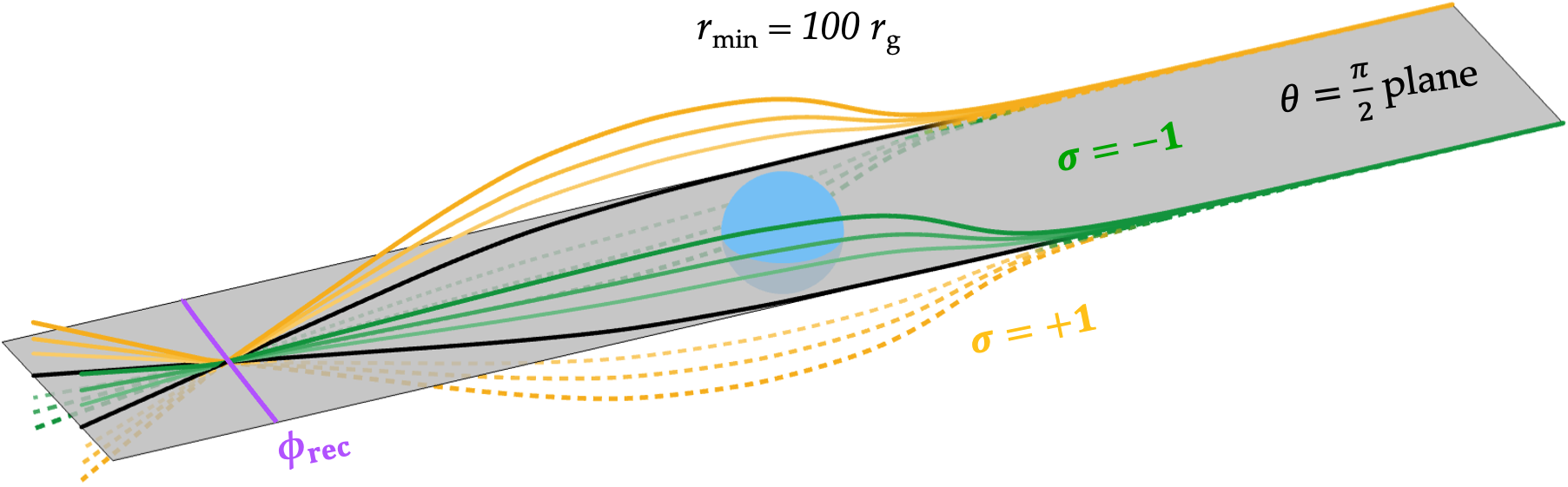}
\caption{Schematic representation of the polarization-induced corrections for trajectories with $r_{\min}=100r_\sg$, starting at incoming infinity. The left- ($\sigma=+1$) and right- ($\sigma=-1$) circularly polarized rays are depicted in yellow and green, respectively. The corresponding geometric-optics trajectories (black curves) lie in the $\theta=\pi/2$ plane. Portions of the polarized trajectories above and below this plane are represented by solid and dashed curves, respectively. All corrected rays reconverge onto their corresponding geometric-optics trajectories at $\phi_{\mathrm{rec}}\approx\pi$ (highlighted in purple).}
	\label{fig:schematic.100}
\end{figure}

Using the   perturbative expansion $b\defeq \ell/r_\sg\gg 1$  used in Eq.~\eqref{u-perturbative}, we find that $r=r_\mathrm{rec}$ and $\phi=\phi_\mathrm{rec}$ corresponding to the first reconvergence $(\vartheta=0)$ are given by
\be
r_\mathrm{rec}=\frac{\ell^2}{2r_\sg}\left(1-\frac{3\pi}{8}b^{-1}+\cO(b^{-2})\right),
\label{r_reconvergence}
\ee
\be
\phi_\mathrm{rec}= \pi+\frac{3\pi}{16}b^{-2}+\cO(b^{-3}).
\label{phi reconvergence}
\ee
The remarkable feature in the far-field regime, where $b\gg1$, is that the first reconvergence occurs at $\phi_{\mathrm{rec}}\approx\pi$, very close to the azimuthal angle at which the geometric-optics geodesics focus as illustrated for the $r_\mathrm{min}=100\ r_\sg$ trajectory in Fig.~\ref{fig:schematic.100}. 
Numerically, $\phi_\mathrm{rec}$ remains close to $\pi$ also for near-photon-sphere trajectories: for $\phi_{(\infty)}=20\pi$ ($r_\mathrm{min}\approx1.5\,r_\sg$) we find $\phi_\mathrm{rec}\approx1.03\pi$. This regime lies outside the range of the far-field expansion~\eqref{phi reconvergence}; the value is consistent with the general bound $\pi/2<\phi_\mathrm{rec}<\sqrt3\,\pi$. 

\begin{figure}[!htbp]
	\centering
	\includegraphics[width=.95\linewidth]{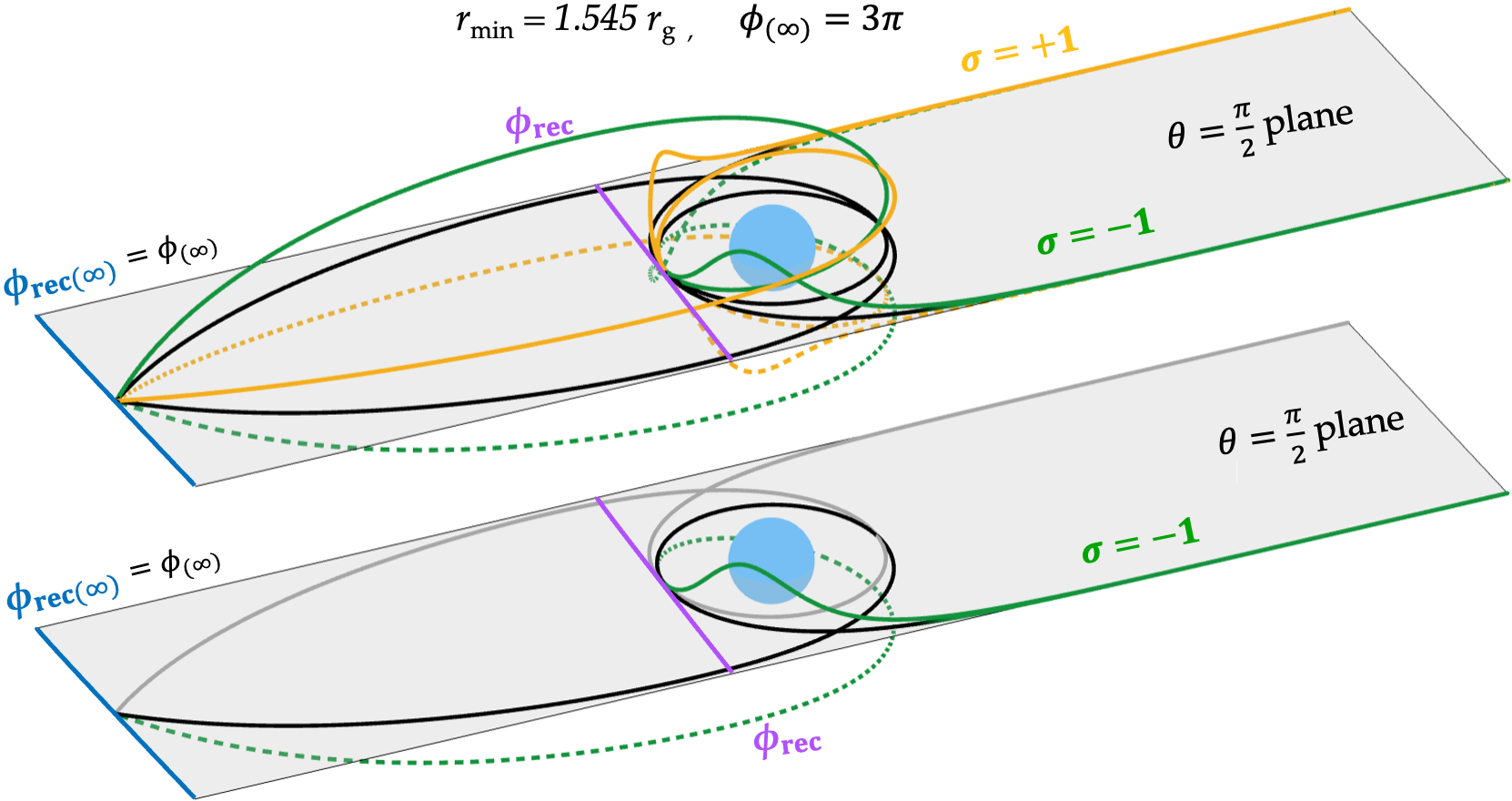}
\caption{Schematic representation of the polarization-induced corrections for the $\phi_{(\infty)}=3\pi$ trajectory, corresponding to $r_\mathrm{min}\approx 1.545\ r_\sg$. The first reconvergence occurs at $\phi_{\mathrm{rec}}\approx\pi$ (highlighted in purple), while the second, angular reconvergence occurs at outgoing infinity, where $\phi_{\mathrm{rec}(2)}=3\pi$ (highlighted in blue): there the rays are asymptotically parallel to the equatorial plane but displaced from it. (a) Both equatorial ($\theta =\frac{\pi}{2}$) geodesics and their circularly polarized rays are shown. (b) Only one geodesic and its corresponding right-circularly polarized ray ($\sigma=-1$) are retained to better illustrate the polarization-induced deviation.}
	\label{fig:schematic.3pi}
\end{figure}

For trajectories with $\phi_{(\infty)}=(2n+1)\pi$, $n\geqslant1$, there is a second reconvergence, at outgoing infinity. It follows from Eq.~\eqref{vartheta} that $\vartheta_{(\infty)}=0$ if and only if $\phi_{(\infty)}=(2n+1)\pi$, exactly where the geodesics also focus. This reconvergence is actually an asymptotic alignment: the outgoing rays of both helicities are asymptotically parallel to the equatorial plane, but displaced from it by a constant distance,
\be
\lim_{r\to\infty}r\vartheta=\frac{\sqrt2\,\sigma a_\infty}{\omega},
\ee
where $a_\infty$ is the value of $a$ at outgoing infinity. The two helicities thus emerge along parallel asymptotes on opposite sides of the plane, separated by $2\sqrt2\,|a_\infty|/\omega$. As for the first reconvergence, its location does not depend on the frequency; only this displacement scales as $1/\omega$.
The $\phi_{(\infty)}=3\pi$ trajectory corresponding to $r_\mathrm{min}\approx 1.545\ r_\sg$ depicts this feature in Fig.~\ref{fig:schematic.3pi}.

\subsection{Exact conservation of ${\bfL}^2$}\label{ss:L2}

The three Killing contractions $L_a\defeq\al\cdot\bxi_a$  are the components of the orbital angular-momentum vector in the Cartesian orthonormal triad $\hat{\mathbf{x}},\hat{\mathbf{y}},\hat{\mathbf{z}}$. 
Hence its square magnitude is
\be
L^2\defeq \bfL^2= {r^4}\big[(l^\theta)^2+\sin^2\theta (l^\phi)^2\big].
\ee
Then the reduced angular momentum is
\be 
\ell\defeq {\frac{L_\rin}{E} = L_\rin},
\ee
as elsewhere in this work.

This quantity is conserved, despite the presence of spin-curvature coupling $\aw$. Indeed, 
its time derivative is
\be
\frac{d L^2}{d\tau}=\frac{4 l^r}{r}L^2+2r^4\big(l^\theta\dot l^\theta+\sin\theta\cos\theta\, l^\theta (l^\phi)^2+\sin^2\theta\, l^\phi\dot l^\phi\big).
\ee
Substituting the time derivatives from the exact expressions in Eqs.~\eqref{dl-theta} and \eqref{dl-phi} leads to  
the standard cancellation of Christoffel pieces of the radial and spherical terms.
Remarkably, the spin-orbit terms also mutually cancel,
\be
\frac{3\sigma r^3 f'}{\omega }\Xi {l^\theta l^\phi} \sin\theta -\frac{3\sigma r^3 f'}{\omega }\Xi {l^\theta l^\phi} \sin\theta  =0
\ee
Hence $L^2$ is a constant of motion of the first-order post-eikonal system.

This is an intriguing exact result for the model and begs the question: Are there more exact symmetries which are higher order in momentum? In distinction with the conserved charges  of Sections~\ref{s:killing} and \ref{sec: Hidden syms} which are either nonlocal or truncated to be useful, the magnitude of the orbital angular momentum is conserved exactly within the model of Eqs.~\eqref{n-prop} and \eqref{model-F2}.

This conservation holds for an arbitrary metric function $f(r)$. This happens because the only change in the form of the equation of motion is in the non-geodesic terms where
\begin{align}
&\frac{3r_\sg}{r}\to  r(f'-rf''),\\
&\frac{3r_\sg}{r^2}\to f'+\frac{2(1-f)}{r}.
\end{align}

It has several interesting consequences that we describe below.

\subsubsection{Consequences: effective dynamical system}

The simplification of the dynamical system stems from two sources. 
As expected, a combination of the null condition and the conservation of $L^2$ reduces the tangent vector $\al$ to two degrees of freedom only:
\begin{align}
&l^\phi=\pm\frac{1}{\sin\theta}\sqrt{\frac{\ell^2}{r^4}-(l^\theta)^2}, \\
&l^t=\frac{1}{f}\sqrt{(l^r)^2+\frac{f \ell^2}{r^2}},
\end{align}
where the sign of $l^\phi$ is determined by the initial conditions and extended by continuity.

Moreover, components of $\al$ and $\an$ enter the spin-orbit force term via the combinations $\Xi$ and $\Delta$. A direct calculation shows that their time evolution is governed by a pair of coupled equations,
\begin{align}
&\dot\Xi=-\frac{l^t f+l^r\Xi}{r}+\frac{3\sigma r_\sg}{4\omega r^3}D(1+D^2-3\Xi^2), \label{dXi}\\
&\dot D=-\frac{l^r}{r}D+\frac{3\sigma r_\sg}{4\omega r^3}\Xi(\Xi^2-3D^2-1). \label{dD}
\end{align}
where 
\be
D\defeq r^2{\sin \theta}\,\Delta,
\ee
is a convenient dimensionless quantity.
Again, the structure of these coupled equations is preserved for a general $f(r)$.

As a result the full nonlinear closed system of equations consists of two second-order ODEs Eqs.~\eqref{dl-r} and \eqref{dl-theta} and two first-order ODEs Eqs.~\eqref{dXi} and \eqref{dD}.

\subsubsection{The photon sphere}\label{SUB:The photon sphere}

The circular orbit $r=\tfrac{3}{2}r_\sg$ is an unstable solution of the equations of motion in the geometric optics approximation.
The full autonomous spin-optics equations exclude an orbit that stays at this radius, as the following simple calculation shows. 
Consider a trajectory with the constant radius
\be
{r\equiv r_\circ}=\frac{3}{2}r_\sg, \qquad l^r\equiv 0, \qquad \ell=\sqrt{3}r_\circ, 
\ee
and thus
\be
f(r_\circ)\equiv \frac{1}{3}, \qquad l^t=\frac{\ell}{r_\circ\sqrt{f}}=3. 
\ee
With this data the left-hand side of Eq.~\eqref{dl-r} is zero, and thus
\be
-\frac{3\sigma r f f'}{2\omega  }\Delta l^t \sin\theta \equiv 0, 
\ee
and thus $D(\tau)\equiv 0$ through the motion. 

Using $l^r=0$ and $D=0$ the evolution equation \eqref{dXi} for $\Xi$ reduces to 
\be
\dot\Xi={-\frac{f l^t}{r_\circ}}= -\frac{1}{r_\circ}, \label{dXi0}
\ee
{with $\Xi(0)=\Xi_0$, where $\Xi_0$ is fixed by $\an(0)$; for the Newton-gauge tetrad of Appendix~\ref{App: Newton gauge}, $\Xi_0=0$, which is assumed below},  while 
\be
\dot D=\frac{3\sigma r_\sg}{4\omega r_\circ^3}\Xi(\Xi^2-1). 
\ee
To maintain $D(\tau)=0$ the equality  {$\Xi(\tau)=0,\pm 1$} must hold, which contradicts Eq.~\eqref{dXi0}.

It is also easy to see what radial acceleration prevents {$r=r_\circ$} from being a solution. 
Eq.~\eqref{dl-r} implies that while $r\approx r_\circ$ the radial acceleration is
\be
w^r= {-\frac{\sigma}{\omega r_\circ^2}}D ,
\ee
while the azimuthal angle and the affine parameter are related via
\be
\phi=\frac{\sqrt{3}}{r_\circ}\tau. \label{tau-phi}
\ee
Then a direct integration results in
\be
D(\phi)\approx \frac{\sigma}{18 \omega r_\sg}\phi^2,
\ee
and, for photons ($\sigma^2=1$),
\be
w^r\approx-\frac{2}{81\omega^2 r_\sg^3}\phi^2=-\frac{8}{243\omega^2 r_\sg^5}\tau^2,
\ee
where we dropped the higher order terms in $\phi$. 
Note that the sign of $\sigma$ does not enter, as a term proportional to it would permit a gauge-invariant and measurable distinction between the two helicities, such as different capture outcomes, which is forbidden by the reflection symmetry of a spherically symmetric spacetime.

If the capture separatrix shifts perturbatively from $r_\circ$, its radius has the form
\be
r_\mathrm{capt}=r_\circ\left[1+\cO\left(\frac{1}{\omega^2r_\circ^2}\right)\right] .
\ee
Within the first post-eikonal description, where all corrections are linear in $\sigma$, the reflection-symmetry argument above excludes a first-order shift of the capture separatrix; a shift, if present, is a second-order effect.

\subsubsection{Consequences: Orbital angular momentum precession and obstructions to secular perturbation theory}\label{s:obstruct}

Conservation of the square of the orbital angular momentum is best understood together with its precession. 
Putting the Killing contractions $L_a$ together we have
\be 
\bfL=L_x\hat{\mathbf{x}}+L_y\hat{\mathbf{y}}+L_z\hbz={r^2}(l^\theta \hat{\mathbf{e}}_\phi-\sin\theta l^\phi\hat{\mathbf{e} }_\theta),
\ee
where $\hat{\mathbf{e}}_{\theta,\phi}$  are the orthonormal spherical directions.

The propagation equations for $\al$ and $\an$ result in the exact evolution equation
\be
\frac{d\bfL}{d\tau}=\Omega_L\hat{\mathbf{e}}_r\times\bfL,
\ee
where the angular velocity of precession is given by
\be
\Omega_L=-\frac{3\sigma r_\sg}{2\omega r^3}\Xi.
\ee
This makes the conservation of $L^2$ immediate, but also clarifies the obstruction to extending the usual linear perturbation theory into a secular regime. 

We can choose the initial orbital plane such that 
\be
\bfL(0)=L\hbz. 
\ee
At the first order the beginning of the precession is represented by a transverse correction,
\be
\bfL(\tau)=L\hbz+\delta\bfL_\perp(\tau)+\ldots,
\ee
In the strong-field regime where we are interested in the secular corrections the precession frequency is
\be
\Omega_L=\cO\left(\frac{\epsilon}{r_\sg}\right).
\ee
If this first-order rotation accumulates coherently (for example, in motion close to the photon sphere), integration over an interval $\tau$ gives
\be
\frac{\delta\bfL_\perp}{L}=\cO\left(\frac{\epsilon\tau}{r_\sg}\right).
\ee

At the same time, the conservation of $L^2$  requires the component along the  (current) $z$-direction to satisfy
\be
L_z=\sqrt{L^2- {(\delta \bfL_\perp)^2}} 
\ee
Consequently, at the latest at
\be
\tau_\mathrm{sec}\sim \omega r_\sg^2
\ee
the effect is no longer a small transverse correction: it is a finite rotation of the orbital angular momentum. The linear perturbative expansion about the original orbital plane  loses its ordering. 

Near the photon sphere, however, the breakdown happens much earlier. The geodesic equation  gives for $\delta r\defeq r-r_\circ$
\be
 {\delta\ddot r}\approx\frac{4}{3r_\sg^2} {\delta r},
\ee
forcing the exponentially growing deviation
\be
\delta r\propto \exp\left(\frac{2\tau}{\sqrt{3}r_\sg}\right)=e^\phi, 
\ee
where we used Eq.~\eqref{tau-phi} to obtain the last expression.

As the radial departure from $r_\circ$ is generated by $w^r$, which is of second order in $1/\omega$, we have
\be 
\frac{\delta r}{r_\sg}\sim \epsilon^2 e^\phi.
\ee
The first-order approximation therefore clearly breaks down when
\be
\epsilon^2 e^{\phi_1}\sim1. 
\ee
Therefore,
\be
\tau_1= {\frac{\sqrt{3}}{2}\phi_1 r_\sg}\sim r_\sg \ln(\omega r_\sg)\ll \tau_\mathrm{sec}.
\ee
 The reduced nonlinear system derived above can be used to follow the motion beyond this breakdown.

Since $L^2$ is fixed, the expansion may be based on the use of the rotation matrix $R(\tau)$,
 \be
 \bfL(\tau)=R(\tau)\bfL(0).
 \ee
 
The ordinary first-order treatment corresponds simply to expanding this finite rotation about the identity
\be
R=I+\int_0^\tau \!d\tau'\Omega_L(\tau')[\hat{\mathbf{e}}_r(\tau')\times]+\ldots,
\ee
{where the ellipsis represents higher order terms.}
Thus the secular growth of the nominal first-order correction has a simple geometrical interpretation: it is the small-angle expansion of a finite rotation. Retaining $R$ would resum this particular secular effect and preserve $L^2$ identically. 
It does not, however, by itself provide a useful secular perturbation theory. 
Both the angular velocity  and the instantaneous axis depend on the evolving trajectory, so the correction terms can be recovered only from the coupled nonlinear dynamics.

This concludes our discussion of spherically symmetric spacetimes. We next consider approximately conserved quantities in spacetimes admitting a rank-two Killing--Yano tensor.

\section{Symmetries and Killing tensors}\label{sec: Hidden syms}

In Sec.~\ref{Sec: Schwarzschild}, we used the approximately conserved
quantities associated with Killing vectors to obtain analytical results
for post-eikonal scattering in Schwarzschild spacetime. We also showed
that the square of the orbital angular momentum is conserved exactly
within our post-eikonal dynamical model for metrics of the form~\eqref{eq: SSS metric}.
These results motivate the search for additional conserved quantities
that may allow us to extend the analysis to rotating black holes.

The integrability of geodesic motion in Kerr spacetime was established by
Carter's discovery of an additional constant of motion, associated with
a rank-two Killing tensor. This is an example of a ``hidden symmetry'',
closely related to the existence of Killing--Yano tensors, which also
play an important role in spinning-particle dynamics (see
Ref.~\cite{FKK:17} for a review). It is therefore natural to investigate
whether analogous conserved quantities exist in our post-eikonal model.
Following Ref.~\cite{AGO:26}, we explicitly construct the corresponding
corrections to the Killing-tensor charges and establish their
approximate conservation.

The relevant geometric object is a rank-two closed conformal
Killing--Yano (CCKY) tensor $h_{\mu\nu}$. In $d$ spacetime dimensions it
satisfies
\be
\nabla_\rho h_{\mu\nu}
=\g_{\rho\mu}\zeta_\nu-\g_{\rho\nu}\zeta_\mu,
\label{h-z}
\ee
where $\zeta_\mu=(d-1)^{-1}\nabla^\nu h_{\nu\mu}$.
A nondegenerate CCKY two-form, with maximal rank and the maximal
number of functionally independent eigenvalues, is called a principal
tensor. The off-shell Kerr--NUT--(A)dS class admits such a tensor; in
this class $\zeta^\mu$ is Killing~\cite{KFK:08,FKK:17}. We also allow
degenerate CCKY tensors, as required for Schwarzschild.

By Hodge duality, a rank-$r$ CCKY tensor generates a rank-$(d-r)$ KY
tensor~\cite{FKK:17}. We choose its overall sign as
\be
Y=-\,{}^\star h,
\qquad
\nabla_{(\lambda}Y_{\mu_1)\mu_2\dots\mu_{d-r}}=0.
\label{eq:KY}
\ee
For rank-two tensors in four-dimensional Lorentzian spacetime,
this convention gives $h={}^\star Y$, since
${}^\star{}^\star=-1$ on two-forms.
Finally, the symmetrized product of any two rank-$r$ KY tensors
generates a Killing tensor:
\begin{align}
\mathbb K_{\mu\nu}(Y_1,Y_2)
&\defeq
(Y_1)_{(\mu|\alpha_1\dots\alpha_{r-1}|}
(Y_2)_{\nu)}{}^{\alpha_1\dots\alpha_{r-1}},\\
\nabla_{(\rho}\mathbb K_{\mu\nu)}&=0.
\end{align}

We henceforth work with rank-two hidden-symmetry tensors in
$d=4$. In higher dimensions the principal tensor generates the
associated tower of hidden symmetries~\cite{FKK:17}; in four dimensions
we can work equivalently with its rank-two KY dual. We denote a Killing tensor by
$K_{\mu\nu}=K_{\nu\mu}$, a KY tensor by
$Y_{\mu\nu}=-Y_{\nu\mu}$, and the Killing tensor constructed from $Y$
by $\mathbb K_{\mu\nu}$.
For an affinely parameterized geodesic with tangent $\al$, the quantities
\begin{align}
Q_K&\defeq K_{\mu\nu}l^\mu l^\nu,\\
Q_Y&\defeq J_\mu J^\mu,
\qquad J_\mu\defeq Y_{\mu\nu}l^\nu,
\end{align}
are conserved. The vector $\mathsf J$ is parallel transported along the
geodesic, $\nabla_l\mathsf J=0$. If the Killing tensor is generated
by $Y$, these charges agree: $Q_{\mathbb K}=Q_Y$.

To extend these charges to our post-eikonal trajectories, we follow
Ref.~\cite{AGO:26} and write the spin-corrected candidate in our
normalization as
\be
Q_K=\omega K_{\mu\nu}l^\mu l^\nu
      +L_{\mu\nu\lambda}S^{\mu\nu}l^\lambda.
\ee
This normalization corresponds to using the physical momentum
$\omega l^\mu$ at the retained order in the usual momentum-based
candidate and dividing that charge by $\omega$; it does not identify
this momentum with the canonical $p_\mu$ of Sec.~II.
The tensor $L_{\mu\nu\lambda}$ is antisymmetric in its first two
indices. For $K=\mathbb K(Y,Y)$, we seek a correction at most quadratic
in $Y$, allowing covariant derivatives and Hodge duals, and determine
its coefficients from the equations of motion, as
in Refs.~\cite{GK:24,AGO:26}. We give the main steps here and the calculation
in Appendix~\ref{App: Con Calc Deets}.

We use Eqs.~\eqref{n-prop} and \eqref{model-F2} to seek a charge
whose derivative is $\mathcal O(\omega^{-1})$, equivalently a normalized
charge $Q_Y/\omega$ whose derivative is $\mathcal O(\omega^{-2})$.
The spacetime is assumed to admit a rank-two KY tensor, as do, e.g., Kerr and Schwarzschild.
The Killing tensor constructed from $Y$ can be expressed in terms of
$h={}^\star Y$ as~\cite{FKK:17}
\be
\mathbb K_{\mu\nu}
=h_{\mu\rho}h_\nu{}^\rho
-\frac12 \g_{\mu\nu}h_{\rho\sigma}h^{\rho\sigma}.
\label{k-deco}
\ee
Define the spin bivector by
$B^{\mu\nu}\defeq i(m^\mu\bar m^\nu-\bar m^\mu m^\nu)
=2e_{(1)}^{[\mu}e_{(2)}^{\nu]}$, so that
$S^{\mu\nu}=\sigma B^{\mu\nu}$.
With the orientation fixed in Sec.~I,
$B^{\mu\nu}=-\varepsilon^{\mu\nu\rho\lambda}l_\rho n_\lambda$ {(see also Footnote~\ref{fn: comp} for the convention comparisons).
The candidate conserved quantity is
\be
Q_Y\defeq
\omega\mathbb K_{\mu\nu}l^\mu l^\nu
+\sigma\Lambda_{\mu\nu\lambda}B^{\mu\nu}l^\lambda,
\label{Q:cand}
\ee
where $\Lambda_{\mu\nu\lambda}(x)=-\Lambda_{\nu\mu\lambda}(x)$
is to be determined. Our transport law gives
\be
\nabla_\tau B^{\mu\nu}
=-2n^{[\mu}B^{\nu]}{}_{\alpha}w^\alpha.
\ee
Moreover,
\be
B^{\mu\nu}l_\nu\equiv0.
\label{Bl-ort}
\ee
Differentiating Eq.~\eqref{Q:cand}, we obtain
\begin{align}
\nabla_\tau Q_Y={}&
\omega(\nabla_\rho\mathbb K_{\mu\nu})l^\rho l^\mu l^\nu
+2\omega\mathbb K_{\mu\nu}w^\mu l^\nu
\nonumber\\
&+\sigma(\nabla_\rho\Lambda_{\mu\nu\lambda})
  l^\rho B^{\mu\nu}l^\lambda
+\sigma\Lambda_{\mu\nu\lambda}(\nabla_\tau B^{\mu\nu})l^\lambda
\nonumber\\
&+\sigma\Lambda_{\mu\nu\lambda}B^{\mu\nu}w^\lambda.
\end{align}
The first term vanishes by the Killing-tensor equation.
Using Eq.~\eqref{model-F1} in the second term gives
\begin{align}
\nabla_\tau Q_Y={}&
\sigma B^{\mu\nu}l^\rho l^\lambda
\left(\nabla_\rho\Lambda_{\mu\nu\lambda}
      -\mathbb K_{\lambda\alpha}R^\alpha{}_{\rho\mu\nu}\right)
\nonumber\\
&+\sigma\Lambda_{\mu\nu\lambda}(\nabla_\tau B^{\mu\nu})l^\lambda
+\sigma\Lambda_{\mu\nu\lambda}B^{\mu\nu}w^\lambda.
\end{align}
The last two terms are $\mathcal O(\omega^{-1})$.
Cancellation of the order-unity derivative therefore requires
\be
B^{\mu\nu}l^\rho l^\lambda
\left(\nabla_\rho\Lambda_{\mu\nu\lambda}
      -\mathbb K_{\lambda\alpha}R^\alpha{}_{\rho\mu\nu}\right)=0.
\label{Lambda-0}
\ee
This has the form of Eq.~(4.16a) in Ref.~\cite{AGO:26}, after accounting
for the overall sign convention for the Killing tensor. The additional
observer-derivative term associated with Eq.~(4.16b) of that reference
is beyond the retained order here: the observer
$t^\mu=(l^\mu+n^\mu)/\sqrt2$ satisfies
$\nabla_\tau t^\mu=\mathcal O(\omega^{-1})$, as discussed in
Sec.~\ref{Sec: Model Comp}. 

To simplify the exposition, we introduce $H$ and recall its relations
to $h$ and $\zeta$:
\begin{align}
&H_{\rho\mu\nu}\defeq\nabla_\rho Y_{\mu\nu},
\qquad H_{\rho\mu\nu}=H_{[\rho\mu\nu]},\\
&h_{\mu\nu}\defeq({}^\star Y)_{\mu\nu}
=\frac12\varepsilon_{\mu\nu\alpha\beta}Y^{\alpha\beta},\\
&\zeta_\mu\defeq-({}^\star H)_\mu
=\frac13\nabla^\rho h_{\rho\mu}
=-\frac16\varepsilon_\mu{}^{\rho\alpha\beta}
  \nabla_\rho Y_{\alpha\beta}.
\label{zeta-def}
\end{align}
The total antisymmetry of $H$ is equivalent to the KY
equation~\eqref{eq:KY}. The symmetric and antisymmetric parts of the
covariant derivative of $\zeta$ are
\be
P_{\mu\nu}\defeq\nabla_{(\mu}\zeta_{\nu)},
\qquad A_{\mu\nu}\defeq\nabla_{[\mu}\zeta_{\nu]}.
\ee
Using Eq.~\eqref{pi-cky}, $\zeta$ is Killing if and only if
\be
P_{\mu\nu}
=\frac12R_{\rho(\mu}h_{\nu)}{}^\rho=0.
\ee
This holds, for example, in all Einstein spaces,
$R_{\mu\nu}=\lambda \g_{\mu\nu}$.
It also holds throughout the off-shell Kerr--NUT--(A)dS class
for the CCKY tensor used here~\cite{KFK:08,FKK:17}.
The vanishing Ricci contraction expresses commutation of the mixed
tensors $h^\mu{}_{\nu}$ and $R^\mu{}_{\nu}$.
For a general CKY tensor this condition need not hold;
see~\cite{GKOP:26}.

We construct $\Lambda$ from the following linear and quadratic
combinations of $Y$, $H$, $h$ and $\zeta$. The linear part is
\be
\Lambda^{(1)}_{\mu\nu\lambda}
=c_1H_{\mu\nu\lambda}+c_2\g_{\lambda[\mu}\zeta_{\nu]},
\ee
and the quadratic part is
\begin{align}
\Lambda^{(2)}_{\mu\nu\lambda}={}&
a_1h_{\mu\nu}\zeta_\lambda
+a_2\zeta_{[\mu}h_{\nu]\lambda}
+a_3\zeta^\rho h_{\rho[\mu}\g_{\nu]\lambda}
\nonumber\\
&+b_1Y_{\mu\nu}\zeta_\lambda
+b_2\zeta_{[\mu}Y_{\nu]\lambda}
+b_3\zeta^\rho Y_{\rho[\mu}\g_{\nu]\lambda}.
\label{eq: L tensor generic}
\end{align}
Additional possible terms with up to two covariant derivatives in the
monomial are either identically zero or expressible as linear
combinations of these terms. The terms with coefficients $c_2$, $a_3$
and $b_3$ do not contribute to $Q_Y$, by Eq.~\eqref{Bl-ort}.
Under a constant rescaling $Y\mapsto\mathfrak{k}Y$, the linear
and quadratic parts have different homogeneity and must satisfy the
conservation condition separately. We set $c_1=0$ and determine the
quadratic correction. In the $P_{\mu\nu}=0$ case the surviving linear
term is proportional to the already available leading Killing charge
$\zeta\cdot l$; its coefficient is not forced to vanish by conservation.

The remaining calculation is given in
Appendix~\ref{App: Con Calc Deets}.
In particular, when $P_{\mu\nu}=0$ and $\zeta$ is Killing, as in
Kerr, one obtains
\be
Q_{Y,P=0}
=\omega\mathbb K_{\mu\nu}l^\mu l^\nu
+\sigma B^{\mu\nu}l^\lambda
 \left(a_1h_{\mu\nu}\zeta_\lambda
       +2\zeta_{[\mu}h_{\nu]\lambda}\right).
\ee
The coefficient $a_1$ is free. Changing it adds
$a_1Q_h(\zeta\cdot l)$ relative to the $a_1=0$ choice, where $Q_h$ is
defined below. This is a product of already available conserved
quantities to the retained order. In~\cite{AGO:26}, the additional
condition associated with Eq.~(4.16b) selects the corresponding
$a_1=2$ representative; that condition is not required at our retained
order. Related conditions enter the involution calculation in
Eq.~(5.30) of that reference. Involution within our model remains a
separate question.

There is also a spin-linear approximately conserved quantity,
R\"udiger's constant~\cite{R:81,R:83}. Using $B^{\mu\nu}l_\nu=0$ and
our duality convention, it is
\be
Q_h=\sigma h_{\mu\nu}B^{\mu\nu}
=2\sigma Y_{\mu\nu}l^\mu n^\nu
=-2\sigma J_\mu n^\mu.
\ee
Its derivative is
\begin{align}
\dot Q_h
&=\sigma(l^\rho\nabla_\rho h_{\mu\nu})B^{\mu\nu}
 +\sigma h_{\mu\nu}\nabla_\tau B^{\mu\nu}
\nonumber\\
&=2\sigma l^\rho \g_{\rho[\mu}\zeta_{\nu]}B^{\mu\nu}
 +\mathcal O(\omega^{-1})
=\mathcal O(\omega^{-1}),
\end{align}
since $B^{\mu\nu}l_\nu=0$.
Thus $Q_h$, as normalized here, is conserved up to a derivative
of order $\omega^{-1}$. This is the corresponding normalized statement
of the result discussed in Sec.~IV.B of Ref.~\cite{AGO:26}. 

We leave integrability, separability and applications to solving the
equations in spacetimes with hidden symmetries to future work.

\section{Discussion}\label{s: disc}

In this work we have provided a detailed discussion of our post-eikonal model for static spherically symmetric spacetimes. 
We have found that the polarization induces corrections to the trajectories of massless particles scattering around the Schwarzschild black hole.
Appendix~\ref{App: Model validity} examines the validity of the model for the trajectories considered and details where the approximations break down.
Moreover, the use of conserved quantities enables the efficient calculation of the correction to null geodesic trajectories.
In particular, the asymptotic polar deviation $\vartheta_{(\infty)}$ was computed analytically. 
The results are in good agreement with the approximate calculations used in Ref.~\cite{MTV:25}.
Interestingly, the reconvergence point of scattering rays is unaffected.

The magnitude of the orbital angular momentum is conserved exactly for static spherically symmetric metrics of the form~\eqref{eq: SSS metric}.
This has strong implications for the existence of the light ring, which is classically unstable.
The post-eikonal corrections with conservation of angular momentum show that the full model admits no exact circular orbit at 3/2 times the Schwarzschild radius and the obstructions to secular perturbation theory were discussed.
Finally, the additional approximately conserved quantities in Ref.~\cite{AGO:26} were shown to persist in our model.

The obvious next steps from a calculational point of view are to explore the integrability and separability properties of our model in general type D spacetimes \cite{PD:76,C:92}
.
This could be done via the Lagrangian/Hamiltonian formulation e.g.\ in Ref.~\cite{GMT:26}; however, a recent breakthrough demonstrating an analytic solution in the Kerr metric~\cite{SW:25} to massive spinning particles of the MPD dipole equations has been applied to calculate modified black hole shadows within the spin-Hall framework~\cite{O:26}.
We should be able to apply similar techniques here.

The model we have presented here applies directly to circularly polarized photons~\cite{F:20} and some wave packets~\cite{HO:22} but it is desirable to go beyond this to consider for example Gaussian wave packets (as in Ref.~\cite{COS:26}) and other kinds which appear in quantum optics setups.
We would then be in a position to describe beyond-equivalence-principle effects for potential satellite experiments.
We leave these directions open for future work.

\appendix

\section{Covariant variation in brief}\label{App: Cov variations}

To vary a Lagrangian of the form of Eqs.~\eqref{eq: L tot} and \eqref{eq: L dyn} we summarize the notions from Ref.~\cite{GMT:26} which simplify covariant variation of objects which are defined only along a worldline. 
Following Refs.~\cite{W:11,S:15} consider the variation of a tensorial object $\Phi$ induced by an infinitesimal diffeomorphism generated by a vector field $\bm{\xi}$,
\begin{equation}
\bar{x}^\mu = x^\mu + \eta\,\xi^\mu(x) + \mathcal{O}(\eta^2) .
\label{eq:infinitesimal.diffeomorphism}
\end{equation}
Here all the following equalities are valid to first order in $\eta$. 
The transformed $\Phi$ is
\begin{equation}
\bar{\Phi}(x + \eta\,\xi) = (I + \eta\,G^\mu_\nu\,\partial_\mu \xi^\nu)\,\Phi(x),
\end{equation}
where $I$ denotes the identity operator in the representation space of $\Phi$ and $G^\mu_\nu$ are the generators of the representation of $\mathrm{GL}(4)$ in which $\Phi$ lives. E. g., on (co)vectors.
\begin{equation}\label{eq: Rep vecs}
(G^\mu_\nu\Phi)^\alpha = \delta^\alpha_\nu \Phi^\mu, \qquad
(G^\mu_\nu\Phi)_\beta=-\delta^\mu_\beta\Phi_\nu.
\end{equation}
We shall denote tensorial fields by $\phi=\phi(x)$ and worldline intrinsic objects by $\psi=\psi(\tau)$. 
In this notation, as in the main text a worldline covariant derivative (of any such object $\Phi$) is
\begin{equation}
\nabla_\tau\Phi = \dot{\Phi}[x(\tau)] + \Gamma^\mu_{\nu\rho}\, l^\rho\, G^\nu_\mu\, \Phi.
\end{equation}
For a spacetime field $\phi(x)$ pulled back to the worldline, $\dot{\phi} \equiv l^\mu \phi_{,\mu}$, and so $\nabla_\tau\phi=l^\mu\phi_{;\mu}$.

The kind of variations induced depends on how objects are compared at two different points or frames. 
The same-point variation is defined only for fields as
\begin{equation}
\delta\phi \defeq \bar{\phi}(\bar{x}) - \phi(\bar{x}).
\label{def:same-point.variation}
\end{equation}
It is a geometric quantity with the same transformation law as $\phi$. 
On the other hand,  the shift variation $\delta_1\phi$ is also defined only for fields,
\begin{equation}
\delta_1 \phi \defeq \phi(\bar{x}) - \phi(x) = \eta\, \xi^\mu \partial_\mu \phi.
\label{def:shift.variation}
\end{equation}
Next, the total variation
\begin{equation}
\delta_2\Phi \defeq \bar{\Phi}(\bar{x}) - \Phi(x) = \eta\, G^\mu_\nu\, \xi^\nu_{,\mu} \Phi
\label{def:total.variation}
\end{equation}
is defined for both fields and worldline tensors. 
Finally, a natural choice is to parallel transport objects from $x\to \bar x$ which is a process defined for objects intrinsic to a worldline which leads to the parallel variation:
\begin{align}
\begin{aligned}
\Phi_\|(\bar{x}) & \defeq \Phi(x) - \eta\, \Gamma^\nu_{\mu\rho}(x)\, \xi^\rho(x)\, G^\mu_\nu\, \Phi(x) \\
&\equiv \Phi(x)+\delta_\|\Phi,
\end{aligned}
\label{def:parallel.transport.variation}
\end{align}
We now need to extend the shift variation to worldline objects  ${\delta_1}\to\hat{\delta}_1$ by prescribing its action as
\begin{align}
&\hat{\delta}_1 \phi = \delta_1 \phi, \\
&\hat{\delta}_1 l^\mu = \delta_2 l^\mu, \qquad \hat{\delta}_1 l_\mu = \g_{\mu\nu} \delta_2 l^\nu +(\delta_1\g_{\mu\nu})l^\nu, \\
&\hat{\delta}_1 \psi = \delta_\|\psi,
\label{eq:hat.delta1.psi}
\end{align}
on fields, tangent vectors, and all other worldline tensors, respectively. 
The extended covariant variation is then defined by
\begin{equation}
\hat{\Delta} \Phi \defeq \hat{\delta}_1 \Phi - \delta_\|\Phi.
\label{def:hat.Delta}
\end{equation}
On worldline objects
\be
\hat\Delta\psi=0,\quad \hat\Delta\nt\psi=\eta\, \tensor{R}{^\alpha_\beta_\mu_\nu}\, \xi^\mu l^\nu G^\beta_\alpha\,\psi.
\ee
This means we generically have a commutation relation between $\nt$ and $\hat\Delta$ for all objects $\Phi$,
\be
[\hat\Delta,\nt]\Phi=\eta\, \tensor{R}{^\alpha_\beta_\mu_\nu}\, \xi^\mu l^\nu G^\beta_\alpha\Phi
\ee

Finally, we  denote as $\delta_x$, the variation of the independent internal degrees of freedom which can change for a fixed worldline point (e.g., frame rotations).
Moreover, we assume that the background metric, on which propagation takes place, is fixed and so
\be
[\delta_x, \nabla_\tau]=0
\ee
Then the total covariant variation is
\begin{equation}
\Delta \defeq -(\hat{\Delta}+\delta_x),
\label{def:covariant.variation}
\end{equation}
and the variation of a Lagrangian depending on such variables is
\be
\delta L=\Delta L\,.
\ee
From these definitions the formulae in the main text can be recovered.

{\section{Hierarchy of approximations}\label{App: Hierarchy of approximations}
Several distinct approximations enter the analysis. 
The three successive levels relevant to the main results are summarized in Table~\ref{tab:approximation-hierarchy}. 
Level 0 defines the underlying	post-eikonal dynamical model, while Levels 1 and 2 introduce additional approximations in obtaining analytical solutions and asymptotic expressions.}

\begin{table}[!htpb]
	\begin{minipage}{0.95\linewidth}
		\centering
		\begin{tabular*}{\linewidth}{@{\extracolsep{\fill}}c c}
			\toprule \toprule
			\small{Approximation} & \small{Expansion parameter}
			\\ \midrule \\[-3mm]
			\small{Level 0: First post-eikonal model} & \small{$\frac{1}{\omega}$}
			\\[1ex]
			\small{Level 1: Perturbation about a geodesic} & \small{$\epsilon = \frac{1}{\omega L}$}
			\\[1ex]
			\small{Level 2: Far-field expansion} & \small{$b^{-1}=\frac{r_\sg}{\ell}\ll 1$}
			\\[1mm]
			\bottomrule \bottomrule
		\end{tabular*}
		\caption{Hierarchy of approximations used in this work. Each successive level introduces an additional approximation beyond the preceding one.}
		\label{tab:approximation-hierarchy}
	\end{minipage}
\end{table}

{Level 0 is the first post-eikonal dynamical model defined by Eqs.~ \eqref{n-prop} and \eqref{model-F2}. 
Although these equations originate from the high-frequency expansion at order $1/\omega$, they can subsequently be solved without further expansion about a geodesic. Accordingly, ``exact'' throughout this work means exact within this dynamical system.}

At Level 1 the solution itself is expanded about a geometric-optics geodesic $\xz(\tau)$,
	\begin{equation}
	x^\mu=\mathring{x}^{\mu}+\epsilon x_1^\mu,
	\qquad
	l^\mu=\mathring{l}^{\mu}+\epsilon l_1^\mu+\cO(\epsilon^2),
\end{equation}
with $\epsilon=1/(\omega L)$. The additional initial data are
\be
x_1^\mu(\tau_0)=0, \qquad l_1(\tau_0)=0.
\ee
In Schwarzschild $L=r_\sg$ is the natural gravitational scale. 
The conserved charges are treated consistently at the same order, as in Eq.~\eqref{Q-1}; their validity within the ASO model is discussed separately above in Appendix~\ref{App: Model validity}.

Level 2 introduces the additional far-field assumption $b=\ell/r_\sg\gg1$. 
It is not required for the transverse solution Eqs.~\eqref{vartheta dot}, \eqref{vartheta} and \eqref{vartheta Infy}, but is used subsequently to obtain the simpler asymptotic expressions such as the maximal polar deviation and the reconvergences.

\section{Newton gauge (tetrad)}\label{App: Newton gauge}

Geodesic propagation on the Schwarzschild background is well understood~\cite{C:92}. 
In particular, conservation of angular momentum restricts motion to a plane, which can be chosen as the equatorial plane of the coordinate system. 
Using the reduced orbital angular momentum $\ell\defeq L_z/E$ and setting the conserved energy to unity, the tangent to a geodesic trajectory  at every point is given by
\be
\cl^\mu = \left(\frac{1}{f(r)} , p , 0 ,\frac{\ell}{r^2} \right),
\ee
where
\be
p=\mp\sqrt{1-\frac{f(r)\ell^2}{r^2}},
\ee
changes sign on transition from the ingoing to the outgoing part of the trajectory. In this form the geodesic is affinely parameterized, as
\be
\nt\alz=\nabla_{\alz}\alz=0.
\ee

One convenient choice of the reference polarizations for a static observer is based on using the local free fall acceleration as the reference direction. 
In this so-called Newton gauge~\cite{BT:11} we have
\begin{align}
&\mathring{m}^\mu = \frac{1}{\sqrt{2}}\left(0 ,\quad \frac{\ell  f}{r} ,\quad \frac{i}{r} ,\quad -\frac{p}{r} \right), \\
&\mathring{\bar{m}}^\mu = \frac{1}{\sqrt{2}}\left(0 ,\quad \frac{\ell  f}{r}\ ,\quad -\frac{i}{r} ,\quad -\frac{p}{r} \right).
\end{align}
Using the NP tetrad properties identifies the second real null vector as
\be
\mathring{n}^\mu = \frac{1}{2}\left(1 , -p f , 0 , -\frac{\ell f}{ r^2} \right).
\ee
The real vectors $\mathring{\sf e}_1=\sqrt2\,\mathrm{Re}\,\amz$, $\mathring{\sf e}_2=\sqrt2\,\mathrm{Im}\,\amz$ and the direction of propagation form a right-handed triad, as in Ref.~\cite{BT:11}. Hence $\alz\wedge\amz$ is self-dual, $\amz$ is the $\sigma=+1$ polarization, and $i\,\alz\wedge\amz\wedge\abmz\wedge\anz=\varepsilon$.
As 
\be
\nabla_{\alz}\amz=\nabla_{\alz}\abmz=\alpha \alz, \qquad \alpha=\frac{\ell r_\sg}{2\sqrt2\,r^3}.
\ee
 these expressions are not yet suitable to represent a parallel-propagated null tetrad.  This is achieved under a particular type I transformation
\begin{align}
& \alz \rightarrow \alz , \\
& \amz \rightarrow \amz + a \alz , \quad  \abmz \rightarrow \abmz+ a^*\alz ,\\
&\anz \rightarrow \anz + a^* \amz + a \abmz + |a|^2\alz ,
\end{align}
where on non-circular orbits the function $a(x)$ has to satisfy
\be
\cl^\mu\partial_\mu a = {p(r)a'(r)} = -\alpha,
\ee
and has a closed expression in terms of elliptic integrals and simple asymptotic expressions when $b=\ell/r_\sg\gg 1$.

\section{Model validity in Schwarzschild}\label{App: Model validity}
	\subsection{Validity of the autonomous spin-optics system (ASO)}
We define a dimensionless local force-control parameter $\upsilon_{\mathrm{loc}}\defeq r\lvert w\rvert$, where by Eq.~\eqref{model-F2 l-transport}, $w^\mu w_\mu=2|\kappa|^2$. Hence, $\upsilon_{\rm loc}$ measures only the transverse component of the curvature force and provides a local force-control indicator rather than a bound on the accumulated trajectory error.
Local perturbative validity of the ASO equations requires $\upsilon_{\mathrm{loc}}\ll1$. We further define
\be
\upsilon(\rho,\Omega)\defeq
\max_\tau\{\upsilon_{\mathrm{loc}}(\tau)\},
\ee
where $\rho\defeq r_{\min}/r_\sg$ is the reduced periastron and the dimensionless frequency $\Omega\defeq\omega r_\sg$.
The condition $\upsilon(\rho,\Omega)\ll1$ ensures that the  force-control parameter remains small throughout the reference trajectory. Figure~\ref{fig:Frolov.contours} shows the contours of $\upsilon$ in the $(\rho,\log_{10}\Omega)$ plane. 
For any fixed periastron outside the photon sphere, this condition can be satisfied by taking $\Omega$ sufficiently large.

For example, for the near-photon-sphere trajectory $\phi_{(\infty)}=4\pi$ (2 azimuthal windings corresponding to $r_\mathrm{min}\approx 1.509\,r_\sg$), satisfying the reference threshold $\upsilon\leq10^{-2}$
throughout the trajectory requires $\Omega\gtrsim436.3$.

However, as the periastron approaches the photon sphere, small perturbations to the reference geodesic can accumulate into substantial trajectory deviations due to the instability of the circular photon orbit. Consequently,
at fixed $\Omega$, the perturbative description may remain reliable only over a finite propagation interval.

\begin{figure}[!htbp]
	\centering
	\includegraphics[width=.95\linewidth]{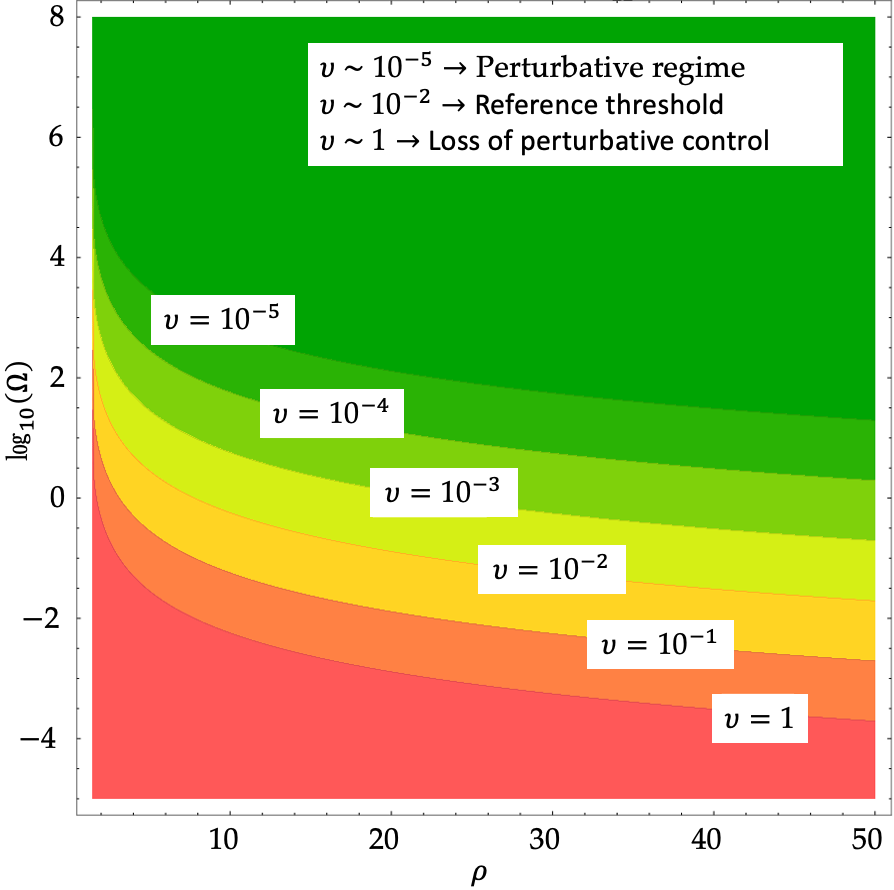}
	\caption{Contours of the dimensionless force-control parameter $\upsilon(\rho,\Omega)$. The perturbative regime requires $\upsilon\ll1$. The yellow contour at $\upsilon=10^{-2}$ represents the adopted reference threshold for perturbative validity, rather than an estimate of the relative error in the trajectory.}
	\label{fig:Frolov.contours}
\end{figure}

\subsection{Validity of the local charges $Q_\xi^{(1)}$}
From Eq.~\eqref{exact-charge}, we see that the nonlocal integrals $I_\xi(\tau)\equiv\int_{\tau_0}^\tau\!X_\xi(\tau')d\tau'$ gives the failure of the local charges $Q_\xi^{(1)}$ to be exactly conserved. In Schwarzschild we find that $X_{\xi_x}$ and $X_{\xi_y}$ vanish on the equatorial reference trajectory, and are of order $\cO(\omega^{-2})$ along the corrected trajectory. Hence $Q_{\xi_x}^{(1)}$ and $Q_{\xi_y}^{(1)}$ are conserved to the order of the model. Since Eqs.~\eqref{vartheta dot}, \eqref{vartheta} and \eqref{vartheta Infy} only depend on $Q_{\xi_x}^{(1)}$ and $Q_{\xi_y}^{(1)}$, they are the first-order results the ASO system would reproduce. In Schwarzschild, to order $\cO(\omega^{-1})$, the current approach reproduces the ASO system exactly.

Furthermore, the integrals $I_{\xi_t}$ and $I_{\xi_z}$ corresponding to $\xi_t$ and $\xi_z$ remain negligible compared to their local counterparts $Q_{\xi_t}^{(1)}$ and $Q_{\xi_z}^{(1)}$. $I_{\xi_t}$ and $I_{\xi_z}$ are evaluated along the reference null geodesic, which is sufficient to determine their leading-order contributions. $Q_{\xi_t}^{(1)}$ and $Q_{\xi_z}^{(1)}$ in the denominators are evaluated at leading order. For the $\phi_{(\infty)}=4\pi$ reference trajectory (two azimuthal windings) at the adopted local force threshold (\(\Omega\simeq436.3\)), we obtain
\begin{align}
\max_\tau\left|\frac{I_{\xi_t}}{Q_{\xi_t}^{(1)}}\right|
\times100 &\simeq 0.006\%,\\
\max_\tau\left|\frac{I_{\xi_z}}{Q_{\xi_z}^{(1)}}\right|
\times100 &\simeq 0.009\%.
\end{align}

In Fig.~\ref{fig:Frolov_vs_conserved}, we compare the analytical conserved-quantity solutions with the numerical solutions of the full nonlinear ASO system, Eqs.~\eqref{n-prop} and \eqref{model-F2}, for four reference trajectories corresponding to $\phi_{(\infty)}=4\pi,\ 5\pi,\ 7\pi$, and $10\pi$. For each trajectory, the dimensionless frequency $\Omega$ is chosen such that $\upsilon=10^{-2}$ along the reference null geodesic.

To quantify the agreement between the analytical 
conserved-quantity solution $\vartheta$ and another solution 
$\vartheta_X$, we define the normalized maximum discrepancy
\be
\vartheta_E\equiv
\frac{\max_\phi|\vartheta(\phi)-\vartheta_X(\phi)|}
{\max_\phi|\vartheta(\phi)|} \times 100.
\ee
The normalization by the maximum absolute polar deviation, rather than by its local value, avoids artificial divergences at the reconvergence points where $\vartheta=0$. Here $X=\mathrm{ASO}$ denotes the numerical solution of the ASO system, $\vartheta_{\rm ASO}$; in Appendix~\ref{App: Conserved vs $b_3=0$}, $X=\mathrm{ff}$ denotes the far-field approximation of Ref.~\cite{MTV:25}.

As shown in Fig.~\ref{fig:Frolov_vs_conserved}, the analytical and numerical solutions agree to within approximately $0.4\%$ and $3.4\%$ for the $4\pi$ and $5\pi$ reference trajectories, respectively. However, as the reference periastron approaches the photon sphere, the discrepancy increases substantially despite the increasing frequency and the fixed value of 
$\upsilon$.
This behavior is consistent with the analysis of Sec.~\ref{s:obstruct}, where radial deviations induced by second-order corrections grow exponentially due to the instability of the circular photon orbit. Consequently, the ASO trajectories undergo fewer azimuthal windings than their corresponding reference geodesics before reaching outgoing infinity. This illustrates that, for trajectories approaching the photon sphere, small higher-order corrections can accumulate into substantial deviations, limiting the predictive accuracy of the ASO system, which is accurate only through first post-eikonal order. Furthermore, the smallness of the local force-control parameter does not guarantee the global validity of the perturbative expansion in this regime.

\begin{figure*}[!t]
	\begin{minipage}[t]{0.5\textwidth}
		\vspace{0pt}
		\includegraphics[width=\linewidth]{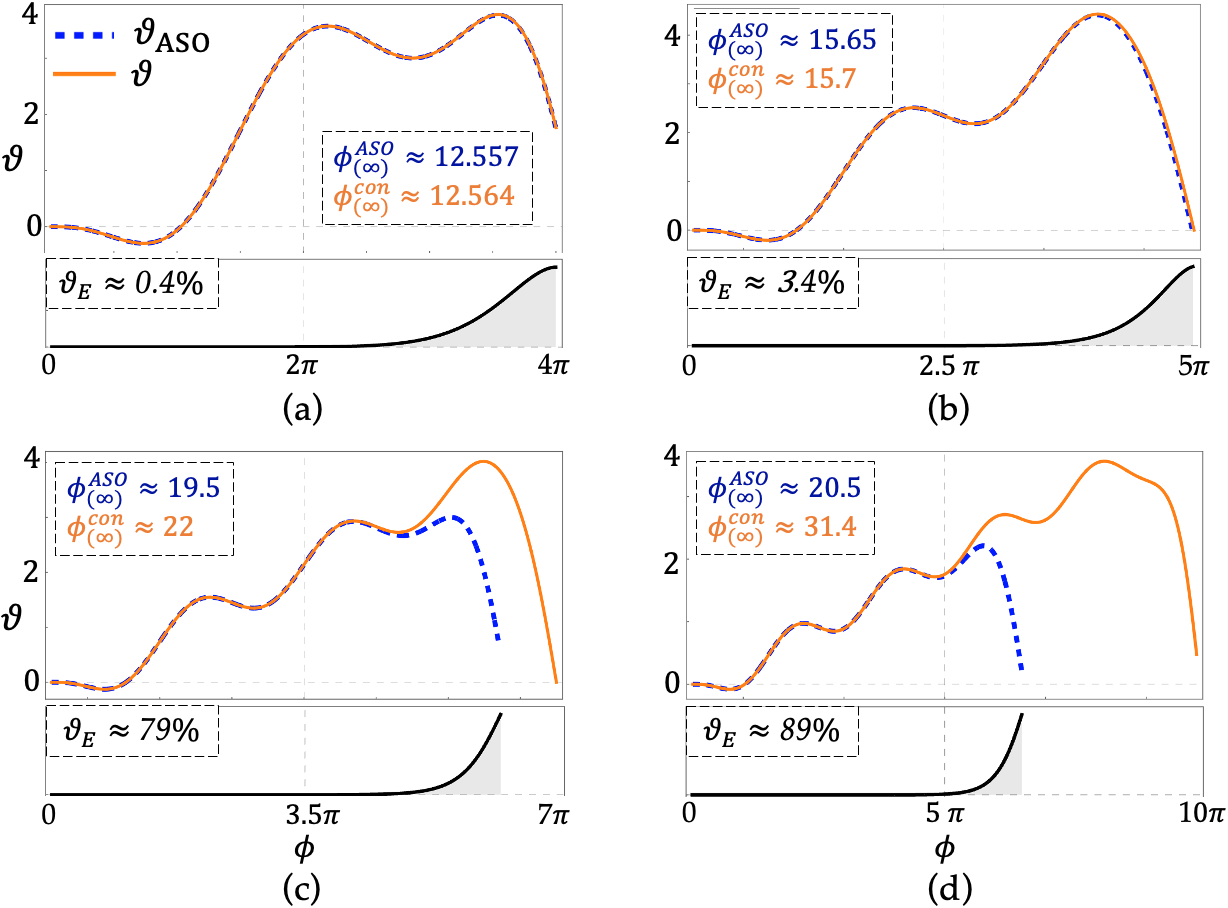}
	\end{minipage}\hfill
	\begin{minipage}[t]{0.45\textwidth}
		\vspace{0pt}
		\caption{{Comparison of the numerical solutions of the autonomous spin-optics system, $\vartheta_{\rm ASO}$ (dashed blue), and the analytical conserved-quantity solutions, $\vartheta$ (solid orange), for equatorial reference null geodesics with $\phi(\infty)=$ (a) $4\pi$, (b) $5\pi$, (c) $7\pi$, and (d) $10\pi$, all with $\sigma=-1$. The inset boxes with $\phi^{ASO}_{(\infty)}$ and $\phi^{con}_{(\infty)}$ indicate the azimuthal accumulation at outgoing infinity for $\vartheta_{\rm ASO}$ and $\vartheta$ trajectories respectively. The lower panels show the normalized discrepancies, with their maximum absolute values $\vartheta_E$ restricted to the azimuthal domain over which both solutions exist. The corresponding dimensionless frequencies are $\Omega\simeq436.3,\ 622.7,\ 1009.5,$ and $1606.9$, respectively, chosen such that $\upsilon=10^{-2}$ along each reference trajectory. The polar deviations in all four panels are expressed in units of $10^{-3}$ rad.}}
		\label{fig:Frolov_vs_conserved}
	\end{minipage}
\end{figure*}

\section{{Comparison with far-field approximation}}\label{App: Conserved vs $b_3=0$}

In this appendix, we compare the results obtained using the conserved quantities with those derived in Ref.~\cite{MTV:25} under a far-field approximation. The notation, geodesic parametrization, and far-field approximation employed in Ref.~\cite{MTV:25} are summarized in
Table~\ref{tab:$b_3$ notation}.

\begin{table}[!htpb]
\begin{minipage}{0.95\linewidth}
\centering
\begin{tabular*}{\linewidth}{@{\extracolsep{\fill}}c c}
\toprule
\small{Quantity} & \small{Notation and definition} \\
\midrule
\small{Reduced radial coordinate}
& \small{$\rho=r/r_\sg$} \\
\small{Azimuthal coordinate} & \small{$\phi$, with $\phi = 0$ at periastron} \\
\small{Radial parametrization}
& \small{$\displaystyle
\rho(\chi)=
\frac{4b_1}{4-(q-b_1+3)(1+\cos\chi)}$} \\
\small{Azimuthal parametrization}
& \small{$\phi(\chi)=2\sqrt{\frac{b_1}{q}}\left[K(k)-F\!\left(\frac{\chi}{2},k\right)
\right]$} \\
\small{Impact parameter}
& \small{$\ell$} \\
\small{Reduced impact parameter}
& \small{$b=\ell/r_\sg$} \\
\small{Radial roots}
& \small{$b_1\geq b_3>b_2$} \\
\small{Periastron}
& \small{$b_1=r_\mathrm{min}/r_\sg, \quad \chi=\pi$} \\
\small{Far-field regime}
& \small{$\displaystyle b_1\gg\frac{3}{2},
\quad\frac{b_3}{b_1}\ll1$} \\
\small{$l^r$ expansion}
& \small{$\textstyle l^r=p_0+\cO(b_3/b_1), p_0=\mp\sqrt{1-\frac{b_1^2}{\rho^2}}$} \\
\bottomrule
\end{tabular*}
\caption{Notation and the far-field approximation used in Ref.~\cite{MTV:25}. There $\phi=0$ at periastron; in the main text $\phi=0$ at incoming infinity.}
\label{tab:$b_3$ notation}
\end{minipage}
\end{table}

Here, $b_1$, $b_2$, and $b_3$ are the three roots of the radial polynomial
\be
\rho^3-b^2\rho+b^2=0,
\ee
and the auxiliary parameters are
\be
q=\sqrt{(b_1-1)(b_1+3)},\qquad
k=\sqrt{\frac{q-b_1+3}{2q}}.
\ee
The functions $F$ and $K$ denote the incomplete and complete elliptic integrals of the first kind, respectively. 
The parameter $\chi$ increases from $\chi_{\mathrm{in}}$ at incoming infinity to $\pi$ at periastron and subsequently to $2\pi-\chi_{\mathrm{in}}$ at outgoing infinity.

The far-field approximation employed in Ref.~\cite{MTV:25} yields relatively lengthy analytical expressions through an iterative procedure and is restricted to trajectories satisfying $b_3/b_1\ll1$. 
In contrast, the current approach yields the compact expressions~\eqref{vartheta dot} and \eqref{vartheta}, without requiring this additional approximation.

\begin{table}[!htpb]
\begin{minipage}{0.95\linewidth}
\centering
\begin{tabular*}{\linewidth}{@{\extracolsep{\fill}}c c c}
\toprule
\multicolumn{1}{c}{\small{Dimensionless quantity}}
& \multicolumn{1}{c}{\small{Present work}}
& \multicolumn{1}{c}{\small{\cite{MTV:25}}} \\
\midrule
\small{$\displaystyle
-\frac{\omega r_\sg b^3}{\sigma}
\vartheta_{(\infty)}$}
& \small{$2+\cO(b^{-1})$}
& \small{$\approx1.78$} \\
\small{$\displaystyle
\frac{r_\sg r_\mathrm{rec}}{\ell^2}$}
& \small{$\displaystyle \frac{1}{2}-\frac{3\pi}{16b} + \cO(b^{-2})$}
& \small{$\approx0.56$} \\
\bottomrule
\end{tabular*}
\caption{Comparison of the far-field predictions for the asymptotic polar deviation $\vartheta_{(\infty)}$ and the first reconvergence radius $r_\mathrm{rec}$.
The results in the last column are the values reported in Ref.~\cite{MTV:25}. The minus sign in the first row converts to the helicity label of Ref.~\cite{MTV:25} (Sec.~\ref{Sec: Schwarzschild}).}
\label{tab:$b_3$ comparison}
\end{minipage}
\end{table}

The present results reproduce the leading-order scaling behavior obtained in Ref.~\cite{MTV:25}, while refining the corresponding numerical coefficients. In particular, the leading-order coefficient of the first reconvergence radius is
$1/2$, rather than the previously reported value of $0.56$.

Moreover, the present analysis reveals the possibility of a second, asymptotic angular reconvergence for trajectories satisfying $\phi_{(\infty)}=(2n+1)\pi$. 
This feature lies outside the far-field scattering regime considered in Ref.~\cite{MTV:25}.

Figure~\ref{fig:Frolov_vs_b3} compares the evolution of the polar deviation $\vartheta$ obtained from the conserved quantities with the far-field approximation of Ref.~\cite{MTV:25}, $\vartheta_\mathrm{ff}$, based on an expansion for large $b$. For the far-field trajectory
$r_\mathrm{min}=100\,r_\sg$, the two results exhibit excellent agreement, with a normalized maximum discrepancy of approximately $0.1\%$.
The discrepancy increases to approximately $1.7\%$ and $12\%$ for trajectories with $r_\mathrm{min}=10\,r_\sg$ and $2\,r_\sg$, respectively. As $r_\mathrm{min}\to r_\circ$, the ratio $b_3/b_1$ approaches unity and the far-field approximation progressively loses its accuracy. This is illustrated by the near-photon-sphere trajectory $r_\mathrm{min}\approx1.509\,r_\sg$, for which
the discrepancy reaches approximately $70\%$.

\begin{figure}[!htbp]
    \centering
    \includegraphics[width=.95\linewidth]{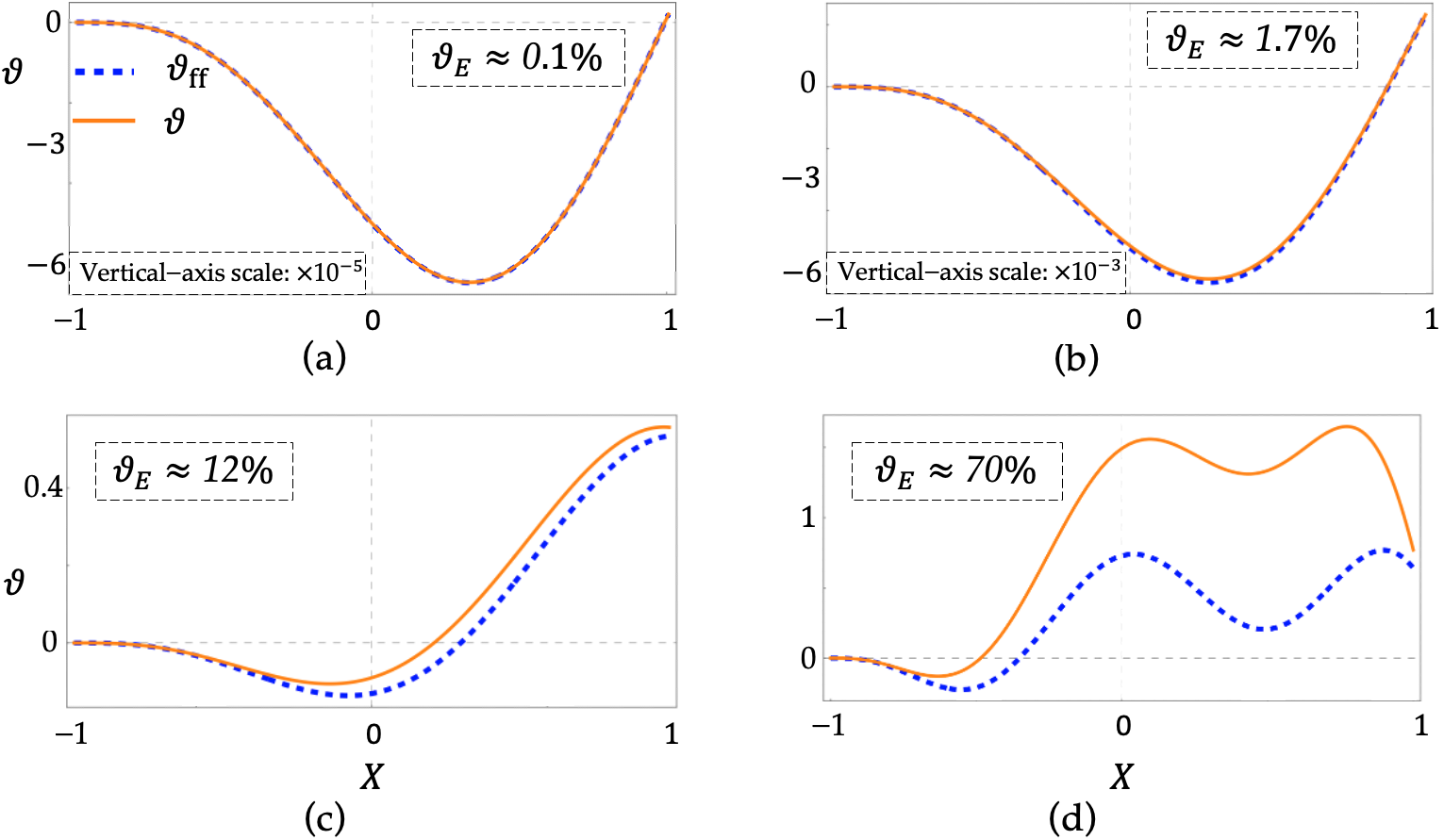}
    \caption{
    Comparison of the polar deviations obtained using the far-field approximation $\vartheta_\mathrm{ff}$ of Ref.~\cite{MTV:25} (dashed blue curves) and the conserved-quantity approach (solid orange curves) for trajectories with (a) $r_\mathrm{min}=100\,r_\sg$, (b) $r_\mathrm{min}=10\,r_\sg$, (c) $r_\mathrm{min}=2\,r_\sg$, and (d) $r_\mathrm{min}\approx1.509\,r_\sg$, all with $\sigma=-1$. The normalized maximum discrepancy $\vartheta_E$ increases as the periastron approaches the photon sphere. Note the different vertical-axis scales.}
    \label{fig:Frolov_vs_b3}
\end{figure}

\section{Analysis of the Schwarzschild null curves}\label{App: Analysis of null geodesics}
Following the standard procedure for the analysis of the null geodesics, we introduce
\be
u\defeq \frac{\ell}{r}, 
\ee
which allows us to write 
\be
p=-\frac{du}{d\phi}.
\ee
A null geodesic defines the equatorial plane and satisfies
\be
\left(\frac{du}{d\phi}\right)^2=1-u^2+\frac{r_\sg}{\ell}u^3,
\ee
or
\be
u''+u=\frac{3r_\sg}{2\ell}u^2.
\ee
In the perturbative regime $b\defeq \ell/r_\sg\gg 1$, 
\be
u=\sin\phi+\frac{r_\sg}{2\ell}(1-\cos\phi)^2+\cO(b^{-2}) \label{u-perturbative}
\ee
and thus
\be
p=-\cos\phi-\frac{r_\sg}{\ell}(1-\cos\phi)\sin\phi+\cO(b^{-2}).
\ee
Rewriting the equation for the correction term in terms of $\phi$ gives
\be
\frac{da}{d\phi}=-\frac{r_\sg}{2\sqrt{2}r}=-\frac{u}{2\sqrt{2}b}.
\ee
The solution is
\be
a=-\frac{1}{2\sqrt{2}b}(1-\cos\phi)+\cO(b^{-2}).
\ee

\subsection{Number of reconvergence points}\label{App: reconvergence}

Consider a scattering geodesic with $b>b_\mathrm{cr}$, entering from incoming infinity at $\phi=0$ with $a=0$ there, together with the first-order polar deviation of Eq.~\eqref{vartheta}. With
\be
\Psi\defeq-u'-\sqrt2\,a\,u ,
\label{Psi-def}
\ee
where the prime denotes $d/d\phi$, Eq.~\eqref{vartheta} reads $\vartheta=-\frac{\sigma}{\omega\ell}(\cos\phi+\Psi)$, and the height above the equatorial plane is
\be
z\defeq-r\vartheta=\frac{\sigma}{\omega}\,\frac{\cos\phi+\Psi}{u} .
\label{z-def}
\ee

\textit{Proposition.} For every $b>b_\mathrm{cr}$, $z$ has exactly one zero at finite $r$, and it lies in $\pi/2<\phi<\sqrt3\,\pi$. In particular, the number of windings does not affect the number of finite reconvergence points.

\textit{Proof.} We use the relations established above,
\begin{align}
&u'^2+fu^2=1,\qquad u''+u=\frac{3u^2}{2b}, \nonumber \\
&a'=-\frac{u}{2\sqrt2\,b},\qquad f=1-\frac{u}{b} .
\label{G-relations}
\end{align}
In the interior of the orbit $u>0$ and $|u'|<1$, while $u'=\pm1$ at incoming and outgoing infinity, respectively. Since $a$ vanishes at incoming infinity and $a'<0$, we have $a<0$ throughout. Since the orbit stays outside the photon sphere, $f>1/3$.

(i) \textit{At most one zero after $\Psi$ reaches 1.} Equations~\eqref{G-relations} give
\begin{align}
&\Psi'=uf-\sqrt2\,a\,u',\qquad u\Psi'-u'\Psi=1, \\
&\left(\frac{\Psi-1}{u}\right)'=\frac{1+u'}{u^2}>0 .
\label{Psi-identities}
\end{align}
The quotient $(\Psi-1)/u$ increases monotonically from $-\infty$ at incoming infinity to $-\sqrt2\,a_\infty>0$ at outgoing infinity. Hence there is exactly one angle $\phi_*$ with $\Psi(\phi_*)=1$, and $\Psi>1$ for $\phi>\phi_*$. Since $\cos\phi\ge-1$, the numerator $\cos\phi+\Psi$ in Eq.~\eqref{z-def} is then strictly positive, so $z$ has no zeros beyond $\phi_*$.

(ii) \textit{Bound on $\phi_*$.} Near incoming infinity $\Psi=-1+\phi^2/2+\cO(\phi^3)$. While $|\Psi|<1$, $\Psi'=(1+u'\Psi)/u>0$, so $-1<\Psi<1$ on $0<\phi<\phi_*$. Expanding $\Psi'^2$ with Eqs.~\eqref{G-relations} gives
\be
\Psi'^2=f\,(1-\Psi^2)+2a^2 ,
\ee
and therefore
\be
\frac{d}{d\phi}\arcsin\Psi=\frac{\Psi'}{\sqrt{1-\Psi^2}}\geqslant\sqrt f>\frac{1}{\sqrt3} .
\ee
Integrating while $\arcsin\Psi$ runs from $-\pi/2$ to $\pi/2$ gives $\phi_*<\sqrt3\,\pi<2\pi$.

(iii) \textit{Exactly one zero before $\phi_*$.} Differentiating Eq.~\eqref{z-def} gives
\be
z'=\frac{\sigma}{\omega}\,\frac{C}{u^2},
\ee
where
\be
C\defeq1-u\sin\phi-u'\cos\phi,\qquad C'=-\frac{3u^2}{2b}\cos\phi. 
\ee
$C$ vanishes at incoming infinity and is negative on $0<\phi\le\pi/2$. On $\pi/2\le\phi\le\pi$ it increases to $C(\pi)=1+u'(\pi)>0$; this point lies on the orbit because scattering orbits have $\phi_{(\infty)}>\pi$. On $\pi\le\phi<2\pi$, $C>0$ because $\sin\phi\le0$ and $|u'|<1$. Thus, on $0<\phi<2\pi$, $C$ has a single zero $\phi_C\in(\pi/2,\pi)$, and $\omega z/\sigma$ decreases from $0^-$ (near incoming infinity $\omega z/\sigma\simeq-\phi^2/(4b)$) on $(0,\phi_C)$, then increases on $(\phi_C,\phi_*]$, using $\phi_*<2\pi$ from step (ii). Since $\omega z(\phi_*)/\sigma=(1+\cos\phi_*)/u(\phi_*)\ge0$, there is exactly one zero in $(\phi_C,\phi_*]\subset(\pi/2,\sqrt3\,\pi)$. Together with step (i), this proves the proposition. $\square$

The zeros of $z$ are the points where the ray crosses the equatorial plane; at finite $r$ they coincide with the zeros of $\vartheta$. At outgoing infinity $z$ does not vanish. If $\phi_{(\infty)}\neq(2n+1)\pi$, then $\vartheta_{(\infty)}\neq0$ and $|z|$ grows without bound. If $\phi_{(\infty)}=(2n+1)\pi$, then $\vartheta\to0$ while $z\to-\sqrt2\,\sigma a_\infty/\omega\neq0$: the ray becomes parallel to the plane without returning to it. This is the angular reconvergence of Sec.~\ref{sec:conserved-quantities}, which is not a zero of $z$. The argument uses the Schwarzschild forms of Eqs.~\eqref{G-relations} and the initial condition $a=0$ at incoming infinity; for a finite starting point the count of zeros has to be re-examined.

\section{Conservation calculation details}\label{App: Con Calc Deets}

\subsection{Explicit coefficient fixing}\label{App: Coef fix}
In this appendix we give the algebraic conditions on the coefficients
of $\Lambda$ in Eq.~\eqref{eq: L tensor generic} obtained by requiring
$\dot Q_Y=\mathcal O(\omega^{-1})$.
The integrability identities used below are derived in the second
subsection.

Introduce
$\Pi^{\mu\nu\rho\lambda}\defeq B^{\mu\nu}l^\rho l^\lambda$
and
$\eP^{\mu\nu\lambda}\defeq
 \Pi^{\mu\nu\rho\lambda}\nabla_\rho$.
The operator acts on each indicated term of the ansatz.
\begin{align}
a_1V_1
&\defeq a_1\eP^{\mu\nu\lambda}
 (h_{\mu\nu}\zeta_\lambda)
\nonumber\\
&=a_1B^{\mu\nu}l^\rho l^\lambda
 \big[(\nabla_\rho h_{\mu\nu})\zeta_\lambda
      +h_{\mu\nu}\nabla_\rho\zeta_\lambda\big]
\nonumber\\
&=a_1B^{\mu\nu}l^\rho l^\lambda
 h_{\mu\nu}\nabla_\rho\zeta_\lambda,
\end{align}
where Eqs.~\eqref{h-z} and \eqref{Bl-ort} were used. The next term is
\begin{align}
a_2V_2
&\defeq a_2\eP^{\mu\nu\lambda}
 (\zeta_{[\mu}h_{\nu]\lambda})
\nonumber\\
&=a_2B^{\mu\nu}l^\rho l^\lambda
 \big[(\nabla_\rho\zeta_\mu)h_{\nu\lambda}
      +\zeta_\mu\nabla_\rho h_{\nu\lambda}\big]
\nonumber\\
&=a_2B^{\mu\nu}l^\rho l^\lambda
 (\nabla_\rho\zeta_\mu)h_{\nu\lambda}.
\end{align}
The other two terms give
\begin{align}
b_1(U+W_1)
&\defeq b_1\eP^{\mu\nu\lambda}
 (Y_{\mu\nu}\zeta_\lambda)
\nonumber\\
&=b_1B^{\mu\nu}l^\rho l^\lambda
 \big[H_{\rho\mu\nu}\zeta_\lambda
      +Y_{\mu\nu}\nabla_\rho\zeta_\lambda\big],
\end{align}
and
\begin{align}
b_2W_2
&\defeq b_2\eP^{\mu\nu\lambda}
 (\zeta_{[\mu}Y_{\nu]\lambda})
\nonumber\\
&=b_2B^{\mu\nu}l^\rho l^\lambda
 \big[(\nabla_\rho\zeta_\mu)Y_{\nu\lambda}
      +\zeta_\mu H_{\rho\nu\lambda}\big]
\nonumber\\
&=b_2B^{\mu\nu}l^\rho l^\lambda
 (\nabla_\rho\zeta_\mu)Y_{\nu\lambda},
\end{align}
where the last equality uses the total antisymmetry of $H$.
Consequently,
\be
\eP\Lambda
=a_1V_1+a_2V_2+b_1(U+W_1)+b_2W_2.
\ee
If $\zeta$ is Killing, $V_1=W_1=0$.

To evaluate $D\defeq\Pi\mathbb K R$, we
separate the metric-proportional term in
Eq.~\eqref{k-deco}:
\be
\mathbb K_{\mu\nu}
=h_{\mu\rho}h_\nu{}^\rho
-\frac12\g_{\mu\nu}h_{\rho\sigma}h^{\rho\sigma}.
\ee
That term drops out because $l^\lambda l^\rho$ is symmetric,
whereas $R_{\lambda\rho\mu\nu}$ is antisymmetric in its first pair.
Thus
\begin{align}
D
&=B^{\mu\nu}l^\rho l^\lambda
  \mathbb K_{\lambda\alpha}R^\alpha{}_{\rho\mu\nu}
\nonumber\\
&=B^{\mu\nu}l^\rho l^\lambda
  h_{\lambda\beta}h_\alpha{}^\beta
  R^\alpha{}_{\rho\mu\nu}.
\label{D-K}
\end{align}
We use the integrability identity derived in the next subsection:
\be
B^{\mu\nu}l^\rho(l^\lambda h_\lambda{}^\alpha)
\mathfrak I_{\alpha\mu\nu\rho}[h]=0,
\ee
where $\mathfrak I$ is defined in Eq.~\eqref{eq: Identity}.
Its contraction gives
\be
-D+2D_2{}+4D_1=0,
\ee
with $D$ given by Eq.~\eqref{D-K} and
\begin{align}
D_2&\defeq B^{\mu\nu}l^\rho l^\lambda
 h_\lambda{}^\alpha h_{\nu\sigma}R^\sigma{}_{\mu\rho\alpha},
\nonumber\\
D_1&\defeq B^{\mu\nu}l^\rho l^\lambda
 h_{\lambda\nu}P_{\rho\mu}.
\end{align}
Using the commutator identity~\eqref{com12} and the CCKY equation gives
\be
D_2=B^{\mu\nu}l^\rho l^\lambda
h_{\nu\lambda}\nabla_\rho\zeta_\mu=V_2.
\ee

For the KY tensor $Y$, its divergence vanishes, so the tensor
$\Pi_{\mu\nu}[Y]$ in the integrability identity is zero.
Equation~\eqref{pi-cky} therefore gives
\be
R_{\rho(\mu}Y_{\nu)}{}^\rho=0.
\ee
With $h={}^\star Y$, the dual relation is
\be
h_{[\mu\nu}P_{\rho]\lambda}=0.
\ee
Expanding and contracting with $B^{\mu\nu}l^\rho l^\lambda$ gives
\be
V_1{}-2D_1=0.
\ee
Combining these results,
\be
D=2V_1+2V_2.
\ee
The cancellation condition~\eqref{Lambda-0} is consequently
\be
(a_1-2)V_1+(a_2-2)V_2+b_1(U+W_1)+b_2W_2=0.
\ee
A solution requiring no additional identities is
$a_1=a_2=2$, $b_1=b_2=0$. It gives
\be
Q_Y=\omega\mathbb K_{\mu\nu}l^\mu l^\nu
+2\sigma B^{\mu\nu}l^\lambda
\big(h_{\mu\nu}\zeta_\lambda+\zeta_{[\mu}h_{\nu]\lambda}\big).
\ee

When $\zeta$ is Killing, $P_{\mu\nu}=0$ and the Killing charge of
Eq.~\eqref{q-kil} is available with $\xi=\zeta$.
Since $V_1=W_1=0$, $a_1$ is unconstrained and
\be
Q_{Y,P=0}=\omega\mathbb K_{\mu\nu}l^\mu l^\nu
+\sigma B^{\mu\nu}l^\lambda
\big(a_1h_{\mu\nu}\zeta_\lambda+2\zeta_{[\mu}h_{\nu]\lambda}\big).
\ee
As explained in Sec.~\ref{sec: Hidden syms}, this freedom adds a
product of already available charges at the retained order.

Alternatively, when $A_{\mu\nu}=0$ and the
symmetrized derivative $P_{\mu\nu}$ is nonzero,
$2V_2=-V_1$. Hence $2a_1=a_2+2$, and a corresponding charge is
\be
Q_{Y,A=0}=\omega\mathbb K_{\mu\nu}l^\mu l^\nu
+\sigma B^{\mu\nu}l^\lambda
\big(a_1h_{\mu\nu}\zeta_\lambda
    +2(a_1-1)\zeta_{[\mu}h_{\nu]\lambda}\big).
\ee
Here one may choose $a_1=1$. This case occurs, for example, in spatially flat FLRW spacetime with $a\propto\eta$.

\subsection{Integrability condition}\label{App: Int con}
We derive the integrability identities used above;
see also Refs.~\cite{B:15,FKK:17}.
In this subsection we allow general dimension $d>2$.

A rank-two conformal Killing--Yano tensor
$Z_{\mu\nu}=-Z_{\nu\mu}$ satisfies
\be
\nabla_{(\alpha}Z_{\beta)\gamma}
=\g_{\alpha\beta}\varsigma_\gamma
-\g_{\gamma(\alpha}\varsigma_{\beta)},
\ee
where
\be
\varsigma_\nu
=\frac{1}{d-1}\nabla^\mu Z_{\mu\nu}.
\ee
Equivalently,
\be
\nabla_\alpha Z_{\beta\gamma}
=\nabla_{[\alpha}Z_{\beta\gamma]}
+2\g_{\alpha[\beta}\varsigma_{\gamma]}.
\label{CKY-def}
\ee
In the four-dimensional application to the closed tensor $h={}^\star Y$,
the first term on the right vanishes. Differentiating Eq.~\eqref{CKY-def} and commuting covariant
derivatives gives the integrability condition
\be
(\nabla_\mu\nabla_\nu-\nabla_\nu\nabla_\mu)Z_{\alpha\beta}
=[\nabla_\mu,\nabla_\nu]Z_{\alpha\beta},
\ee
where the right-hand side is
\be
[\nabla_\mu,\nabla_\nu]Z_{\alpha\beta}
=R^\sigma{}_{\alpha\mu\nu}Z_{\beta\sigma}
+R^\sigma{}_{\beta\mu\nu}Z_{\sigma\alpha}.
\label{com12}
\ee
Combining two copies,
\begin{align}
&[\nabla_\mu,\nabla_\nu]Z_{\alpha\beta}
+[\nabla_\alpha,\nabla_\beta]Z_{\mu\nu}
\nonumber\\
&\quad=R^\sigma{}_{\alpha\mu\nu}Z_{\beta\sigma}
 +R^\sigma{}_{\beta\mu\nu}Z_{\sigma\alpha}
 +R^\sigma{}_{\mu\alpha\beta}Z_{\nu\sigma}
 +R^\sigma{}_{\nu\alpha\beta}Z_{\sigma\mu},
\end{align}
the derivatives of the totally antisymmetric part cancel by
\begin{align}
0&=\nabla_{[\mu}\nabla_{[\nu}Z_{\alpha\beta]]}
\nonumber\\
&=\frac14\big(
 \nabla_\mu\nabla_{[\nu}Z_{\alpha\beta]}
-\nabla_\nu\nabla_{[\mu}Z_{\alpha\beta]}
+\nabla_\alpha\nabla_{[\beta}Z_{\mu\nu]}
-\nabla_\beta\nabla_{[\alpha}Z_{\mu\nu]}
\big).
\end{align}
The resulting identity is~\cite{B:15,AGO:26}
\be
\mathfrak I[Z]\equiv0,
\ee
where
\begin{align}
\mathfrak I_{\alpha\beta\gamma\delta}[Z]\defeq{}&
 Z_{\alpha\rho}R^\rho{}_{\delta\beta\gamma}
+Z_{\beta\rho}R^\rho{}_{\gamma\alpha\delta}
+Z_{\gamma\rho}R^\rho{}_{\beta\delta\alpha}
+Z_{\delta\rho}R^\rho{}_{\alpha\gamma\beta}
\nonumber\\
&+4\big(
 -\g_{\alpha[\beta}\Pi_{\gamma]\delta}
 +\g_{\delta[\beta}\Pi_{\gamma]\alpha}
\big),
\label{eq: Identity}
\end{align}
and $\Pi_{\mu\nu}\defeq\nabla_{(\mu}\varsigma_{\nu)}$.
Contracting gives
\be
\mathfrak I^\gamma{}_{\beta\gamma\delta}
=2R_{\rho(\delta}Z^\rho{}_{\beta)}
+2(d-2)\Pi_{\beta\delta}
+2\g_{\beta\delta}\Pi^\rho{}_{\rho}=0.
\label{int-cont}
\ee
A second contraction, for $d>1$, yields
\be
\Pi^\alpha{}_{\alpha}=0.
\ee
Consequently, for $d>2$,
\be
\Pi_{\mu\nu}
=\frac{1}{d-2}R_{\rho(\mu}Z_{\nu)}{}^\rho.
\label{pi-cky}
\ee

\bibliographystyle{bibstyle}
\bibliography{references}

\end{document}